\documentclass[12pt]{article}

\usepackage[T1]{fontenc}
\usepackage[utf8]{inputenc}
\usepackage{lmodern}
\usepackage[margin=1in]{geometry}
\usepackage{graphicx}
\usepackage{amsmath, amsthm, amssymb, mathtools}
\usepackage{enumitem}
\usepackage{booktabs}
\usepackage{caption}
\usepackage{subcaption}
\usepackage[dvipsnames]{xcolor}
\usepackage{tikz}
\usetikzlibrary{arrows.meta, positioning, calc}
\usepackage[colorlinks]{hyperref}

\newtheorem{lemma}{Lemma}[section]

\theoremstyle{definition}
\newtheorem{definition}[lemma]{Definition}
\newtheorem{example}[lemma]{Example}

\theoremstyle{remark}
\newtheorem{remark}[lemma]{Remark}

\theoremstyle{plain}

\newtheorem{theorem}[lemma]{Theorem}

\newtheorem{openp}[lemma]{Open Problem}

\newcommand{\R}{\mathbb{R}}

\definecolor{darkred}{rgb}{0.7,0,0}
\newcommand{\defncolor}{\color{darkred}}
\newcommand{\dfn}[1]{{\defncolor\emph{#1}}}

\title{Mapper-Based Chunking for Retrieval-Augmented Generation: A Topological Approach to Text Segmentation}

\author{
  Julián Javier Bojaca Mejía\thanks{\texttt{ing.julianmejiab@gmail.com}, Politécnico Grancolombiano, Bogotá, Colombia}
  \and
  Yilber Díaz Morera\thanks{\texttt{ydiazmo@unbosque.edu.co}, Universidad El Bosque, Bogotá, Colombia}
  \and
  Fernando Díaz Morera\thanks{\texttt{ndiazmor@fitchburgstate.edu}, Fitchburg State University, MA, USA}
  \and
  Emiliano Rodríguez Arango\thanks{\texttt{erodriguezar@unbosque.edu.co}, Universidad El Bosque, Bogotá, Colombia}
}

\date{}

\begin{document}

\maketitle

\begin{abstract}
This work evaluates the Mapper algorithm from Topological Data Analysis (TDA)
as a text segmentation strategy for Retrieval-Augmented Generation (RAG) over
Spanish-language documents that lack explicit structure. Fixed-size chunking,
the predominant technique in frameworks such as
LangChain~\cite{langchain2023}, is agnostic to semantic content. We built
retrieval units from the Mapper graph of sentence embeddings produced by the
open-source multilingual-e5-large model~\cite{wang2024multilingual}, using
three strategies ($M_1$, $M_2$, $M_4$), and compared them with fixed-size and
semantic baselines on a corpus of 1{,}733 sentences and 320 test queries,
after calibrating every method on a separate set of queries. Retrieval was
compared at equal token budgets. Mapper did not outperform the best
fixed-size baseline: $M_1$ was close to one-sentence chunks under small
budgets and fell behind three-sentence chunks under large ones, and expanding
retrieval along the Mapper graph added no signal beyond direct similarity of
e5 embeddings. On segmentation, $M_1$ and $M_2$ produced chunks with higher
internal coherence than random contiguous blocks, and all Mapper strategies
placed cuts at points of lower similarity between adjacent sentences than
random cuts, but they did not reproduce the reference boundaries between
answers. We also found that Mapper's parameters must be calibrated to the
embedding model: the usual clustering threshold disabled clustering under e5.
These results characterize what topological segmentation captures and where
it falls short, rather than establishing a retrieval advantage.
\end{abstract}

\section{Introduction}
We dive into applications of \emph{Topological Data Analysis} (TDA) to \emph{Large Language Models} (LLMs). These models, alongside modern vector databases, rely on high-dimensional vector embeddings to encapsulate the semantic meaning of unstructured data. Historically, the evaluation of these embedding models has depended heavily on global aggregate metrics, such as Normalized Discounted Cumulative Gain (NDCG) or average precision~\cite{Wang,Kalervo}.

However, parallel to the rise of LLMs, TDA has emerged as a robust mathematical framework for studying the ``shape'' of high-dimensional point clouds~\cite{Adams,perea,tymochko,Gunnar,Naitzat}. While previous research in computational linguistics has utilized persistent homology to detect geometric properties like polysemy and evolutionary phylogenies, more recent industry case studies have applied navigable TDA clustering (via the \emph{Mapper algorithm}~\cite{Singh-mapper}) to reveal that models with high average scores often harbor hidden, localized clusters of severe under-performance.

Currently, Retrieval-Augmented Generation (RAG) is a technique that incorporates new or domain-specific knowledge into a Large Language Model (LLM) without modifying its parameters through fine-tuning. Instead, given a query, the system retrieves relevant documents from an external corpus and supplies them to the model as context, allowing it to ground its responses in information that was not present in its original training data. However, according to Magesh et al.~\cite{magesh2025hallucination}, the first preregistered empirical evaluation of RAG-based legal research tools shows that these systems still hallucinate, that is, produce answers that sound plausible but contain false information or attribute claims to sources that do not support them. A substantial part of the problem lies in retrieval.

Most RAG systems select the documents that serve as context by measuring textual similarity between the query and each document, often by comparing embeddings (numerical vector representations of text). This procedure can retrieve documents that look relevant but do not apply to the question, such as a decision from another jurisdiction, a statute that has since changed, or a precedent that has been overruled. Because these documents are easily confused with the applicable authority, the model may build its answer on them, rendering the response legally inapplicable even when it reads as plausible. The authors find that LexisNexis (Lexis+ AI), Thomson Reuters (Ask Practical Law AI), and Westlaw (AI-Assisted Research) hallucinate between 17\% and 33\% of the time. Although these rates are lower than those of the general-purpose model GPT-4, naive retrieval is only one of several causes identified; reasoning errors were the most frequent cause in Westlaw's responses. Consequently, the authors point out that every stage of the RAG pipeline can introduce errors, including the design of the semantic search and the quality of the retrieved documents. More broadly, this issue affects critical domains such as healthcare, law, and public policy.

Given this problem, TDA offers a mathematical framework that, through the
Mapper algorithm applied to semantic embeddings, could make it possible to
identify the thematic continuity of a text as a graph structure without
presupposing any prior hierarchical organization. This property motivates its
use as a potential segmentation criterion for Spanish-language document corpora
produced without uniform typographic conventions, a common context in
professional and institutional settings where RAG systems are in high demand.

However, it remains unknown to what extent segmentation based on the Mapper
structure of textual embeddings produces semantically differentiated
boundaries, and what cost or benefit it introduces in the retrieval of relevant
units, when compared against fixed-size and semantic segmentation on the Spanish
corpus studied. Accordingly, this work addresses a single central question: \emph{how
do Mapper-based segments compare with these baselines in boundary quality and in
retrieval under an equal context budget?} We evaluate these two dimensions
separately and under comparable context budgets, treating the interpretability
of the topological structure as a motivation for the approach rather than as a
demonstrated result.

This study evaluates Mapper-based text segmentation against fixed-size and semantic chunking strategies, considering boundary quality and retrieval effectiveness under equal context budgets. The experiments use Spanish-language documents represented by
\href{https://huggingface.co/intfloat/multilingual-e5-large}{multilingual-e5-large}
and the \href{https://tda-mapper.readthedocs.io/en/main/index.html}{tda-mapper}
framework~\cite{simi_tdamapper_docs} to implement the RAG pipeline. The source
code, dataset documentation, and evaluation scripts are publicly available at
\url{https://github.com/yilber-diaz9/TDA_RAG}~\cite{diazmorera2026tdarag}. 


\section{Notation and Preliminaries}
Topological Data Analysis (TDA) provides a rigorous mathematical framework for characterizing the intrinsic structure and geometric shape of complex datasets (for a comprehensive survey, see~\cite{carlsson-vejdemo}). The present study centers on the \emph{Mapper} algorithm~\cite{Singh-mapper}, a foundational TDA method designed to extract and visualize the topological skeleton of high-dimensional data as a combinatorial graph. Specifically, we leverage the \emph{Mapper} construction to develop a novel text segmentation strategy within Retrieval-Augmented Generation (RAG) pipelines for Spanish-language documents.

\subsection{Simplicial Complexes}\label{sec:simplicial}
A standard method for representing topological spaces (up to \emph{homeomorphism}\footnote{Spaces $X$ and $Y$ are \emph{homeomorphic} ($X \cong Y$) if there exists a bijective map $f\colon X \to Y$ such that both $f$ and $f^{-1}$ are continuous, ensuring they share identical topological invariants.}) is through decomposition into elementary, well-understood building blocks. This discretization is classified as a \emph{complex} if the individual components are topologically simple and intersect strictly along lower-dimensional sub-components of the same kind. Such a representation is especially desirable for automated data analysis because it reduces continuous geometry to a tractable, purely combinatorial problem. In what follows, we recall the definition of simplicial complexes, the primary mathematical structures used to extract and model the underlying shape of complex datasets.

\begin{definition}[Abstract Simplicial Complex]\label{def:simplicial_complex}
    An \dfn{abstract simplicial complex} $K$ is an ordered pair $(V, \mathcal{F})$ consisting of a finite vertex set $V$ and a family $\mathcal{F}$ of non-empty subsets of $V$ that is closed under taking non-empty subsets. Specifically, if a simplex $\sigma$ belongs to $\mathcal{F}$, then for any $\tau$ such that $\emptyset \neq \tau \subseteq \sigma$, it must also hold that $\tau \in \mathcal{F}$.
\end{definition}

\noindent
The elements $\sigma \in \mathcal{F}$ are called \dfn{simplices} (or faces), and the \dfn{dimension} of a simplex $\sigma$ is defined as $\dim(\sigma) = |\sigma| - 1$. A simplex of dimension $r$ (which contains $r+1$ vertices) is called an \dfn{$r$-simplex}. Any non-empty subset $\tau \subseteq \sigma$ is called a \dfn{face} of $\sigma$. The dimension of the simplicial complex $K$ itself is the maximum dimension of any of its simplices:
\[
    \dim(K) = \max_{\sigma \in \mathcal{F}} \dim(\sigma).
\]

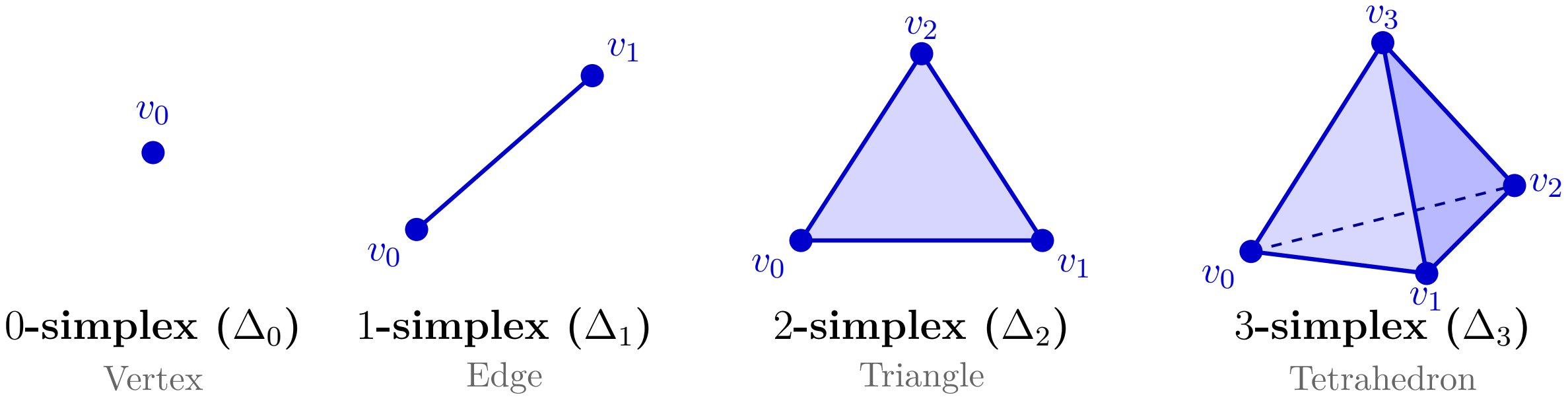
\begin{figure}[htbp]
    \centering
    \begin{tikzpicture}[scale=1.1, every node/.style={font=\small}]

        \begin{scope}[xshift=0cm]
            \fill[blue!80!black] (0, 1) circle (3pt) node[above=4pt] {$v_0$};
            \node[font=\bfseries] at (0, -0.6) {$0$-simplex ($\Delta_0$)};
            \node[font=\footnotesize, gray!80!black] at (0, -1.05) {Vertex};
        \end{scope}

        \begin{scope}[xshift=3.2cm]
            \draw[very thick, blue!80!black] (-0.8, 0.3) -- (0.8, 1.7);
            \fill[blue!80!black] (-0.8, 0.3) circle (3pt) node[below left] {$v_0$};
            \fill[blue!80!black] (0.8, 1.7) circle (3pt) node[above right] {$v_1$};
            \node[font=\bfseries] at (0, -0.6) {$1$-simplex ($\Delta_1$)};
            \node[font=\footnotesize, gray!80!black] at (0, -1.05) {Edge};
        \end{scope}

        \begin{scope}[xshift=7.0cm]
            \fill[blue!20, opacity=0.8] (-1.1, 0.2) -- (1.1, 0.2) -- (0, 1.9) -- cycle;
            \draw[very thick, blue!80!black] (-1.1, 0.2) -- (1.1, 0.2) -- (0, 1.9) -- cycle;
            \fill[blue!80!black] (-1.1, 0.2) circle (3pt) node[below left] {$v_0$};
            \fill[blue!80!black] (1.1, 0.2) circle (3pt) node[below right] {$v_1$};
            \fill[blue!80!black] (0, 1.9) circle (3pt) node[above] {$v_2$};
            \node[font=\bfseries] at (0, -0.6) {$2$-simplex ($\Delta_2$)};
            \node[font=\footnotesize, gray!80!black] at (0, -1.05) {Triangle};
        \end{scope}

        \begin{scope}[xshift=11.2cm]
            \coordinate (v0) at (-1.2, 0.1);
            \coordinate (v1) at (0.4, -0.1);
            \coordinate (v2) at (1.2, 0.7);
            \coordinate (v3) at (0.0, 2.0);

            \fill[blue!18, opacity=0.85] (v0) -- (v1) -- (v3) -- cycle;
            \fill[blue!32, opacity=0.85] (v1) -- (v2) -- (v3) -- cycle;

            \draw[thick, dashed, blue!60!black] (v0) -- (v2);
            \draw[very thick, blue!80!black] (v0) -- (v1) -- (v2) -- (v3) -- cycle;
            \draw[very thick, blue!80!black] (v1) -- (v3);

            \fill[blue!80!black] (v0) circle (3pt) node[below left] {$v_0$};
            \fill[blue!80!black] (v1) circle (3pt) node[below] {$v_1$};
            \fill[blue!80!black] (v2) circle (3pt) node[right] {$v_2$};
            \fill[blue!80!black] (v3) circle (3pt) node[above] {$v_3$};

            \node[font=\bfseries] at (0, -0.6) {$3$-simplex ($\Delta_3$)};
            \node[font=\footnotesize, gray!80!black] at (0, -1.05) {Tetrahedron};
        \end{scope}

    \end{tikzpicture}
    \caption{Geometric representations of low-dimensional simplices: a $0$-simplex (vertex), a $1$-simplex (edge), a $2$-simplex (filled triangle), and a $3$-simplex (solid tetrahedron).}
    \label{fig:simplices}
\end{figure}

\noindent
While an abstract simplicial complex is a purely combinatorial object, each $r$-simplex carries a natural geometric interpretation in Euclidean space as the \emph{convex hull} (see Remark~\ref{rem:geom_realization}) of $r+1$ affinely independent points: a $0$-simplex is a single point (vertex), a $1$-simplex is a line segment (edge), a $2$-simplex is a filled triangle, and a $3$-simplex is a solid tetrahedron (see Figure~\ref{fig:simplices}).

\begin{remark}[Standard Geometric Simplex and Geometric Realization]\label{rem:geom_realization}
    To bridge the combinatorial structure of an abstract simplicial complex $K = (V, \mathcal{F})$ with a concrete topological space, we construct its \dfn{geometric realization}. Suppose the finite vertex set $V = \{v_1, v_2, \dots, v_n\}$ is identified with the standard basis $\{\mathbf{e}_1, \mathbf{e}_2, \dots, \mathbf{e}_n\}$ of $\R^n$. Because standard basis vectors are affinely independent, any abstract $r$-simplex $\sigma = \{v_{i_0}, v_{i_1}, \dots, v_{i_r}\} \in \mathcal{F}$ corresponds to a geometric $r$-simplex $|\sigma| \subseteq \R^n$ given by the \dfn{convex hull} of its vertices:
    \[
        |\sigma| = \operatorname{\mathbf{conv}}(\mathbf{e}_{i_0}, \mathbf{e}_{i_1}, \dots, \mathbf{e}_{i_r}) := \left\{ \mathbf{w} \in \R^n : \mathbf{w} = \sum_{k=0}^r \lambda_k \mathbf{e}_{i_k}, \quad \lambda_k \ge 0, \quad \sum_{k=0}^r \lambda_k = 1 \right\}.
    \]
    In the special case where $\sigma$ consists of all $n$ basis vectors of $\R^n$, this convex hull is called the \dfn{standard $(n-1)$-simplex}, denoted $\Delta_{n-1}$ (e.g., see Figure~\ref{fig:simplices}).

    The \dfn{geometric realization} of the entire complex $K$, denoted by $\|K\|$, is defined as the union of the geometric simplices corresponding to all elements in $\mathcal{F}$:
    \[
        \|K\| := \bigcup_{\sigma \in \mathcal{F}} |\sigma| \subseteq \R^n,
    \]
    equipped with the \emph{subspace topology}\footnote{Given a topological space $(X, \tau)$ and a subset $Y \subseteq X$, the \emph{subspace topology} on $Y$ is defined as $\tau_Y = \{ U \cap Y \mid U \in \tau \}$. Thus, a subset of $\|K\|$ is open if and only if it is the intersection of $\|K\|$ with an open set from the standard Euclidean topology on $\R^n$.} inherited from the standard Euclidean topology on $\R^n$. Up to homeomorphism, the topological space $\|K\|$ depends solely on the combinatorial data of $K$. Consequently, when applying results such as the Nerve Theorem (see Theorem~\ref{thm:nerve}), we frequently abuse notation slightly by referring to an abstract simplicial complex $K$ and its geometric realization $\|K\|$ interchangeably.
\end{remark}

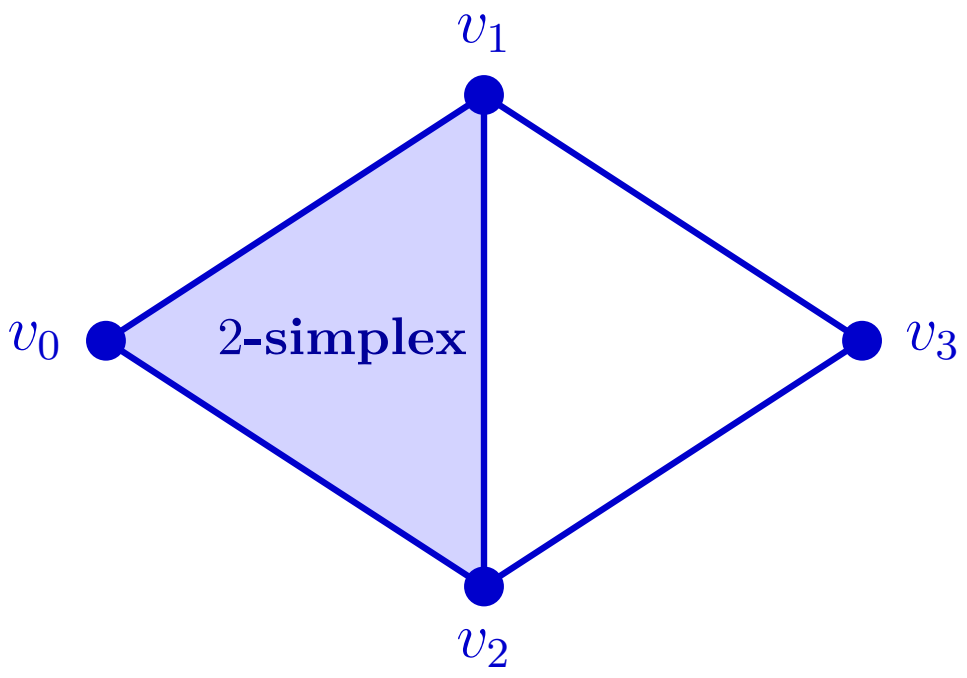
\begin{figure}[htbp]
    \centering
    \begin{tikzpicture}[scale=1.25, every node/.style={font=\small}]

        \coordinate (v0) at (-2.0, 0);
        \coordinate (v1) at (0, 1.3);
        \coordinate (v2) at (0, -1.3);
        \coordinate (v3) at (2.0, 0);

        \fill[blue!20, opacity=0.85] (v0) -- (v1) -- (v2) -- cycle;

        \draw[very thick, blue!80!black] (v0) -- (v1) -- (v2) -- cycle;
        \draw[very thick, blue!80!black] (v1) -- (v3) -- (v2);

        \fill[blue!80!black] (v0) circle (3pt) node[left=4pt, font=\bfseries] {$v_0$};
        \fill[blue!80!black] (v1) circle (3pt) node[above=4pt, font=\bfseries] {$v_1$};
        \fill[blue!80!black] (v2) circle (3pt) node[below=4pt, font=\bfseries] {$v_2$};
        \fill[blue!80!black] (v3) circle (3pt) node[right=4pt, font=\bfseries] {$v_3$};

        \node[blue!60!black, font=\footnotesize\bfseries] at (-0.75, 0) {$2$-simplex};
        \node[gray!80!black, font=\footnotesize\itshape] at (0.75, 0) {};

    \end{tikzpicture}
    \caption{A planar geometric realization $\|K\|$ of the abstract simplicial complex $K$ from Example~\ref{ex:geom_realization}. The shaded region represents the $2$-simplex $\{v_0, v_1, v_2\}$, whereas the unshaded cycle on the right consists solely of three $1$-simplices.}
    \label{fig:example_complex}
\end{figure}

\begin{example}[Geometric Realization of a $2$-Complex]\label{ex:geom_realization}
    Consider the abstract simplicial complex $K = (V, \mathcal{F})$ on the four-element vertex set $V = \{v_0, v_1, v_2, v_3\}$, whose family of simplices $\mathcal{F}$ consists of $10$ subsets organized by dimension as follows:
    \begin{itemize}
        \item \textbf{$0$-simplices (vertices):} $\{v_0\}, \{v_1\}, \{v_2\}, \{v_3\}$.
        \item \textbf{$1$-simplices (edges):} $\{v_0, v_1\}, \{v_0, v_2\}, \{v_1, v_2\}, \{v_1, v_3\}, \{v_2, v_3\}$.
        \item \textbf{$2$-simplices (triangles):} $\{v_0, v_1, v_2\}$.
    \end{itemize}
    One can readily verify that $\mathcal{F}$ is closed under taking non-empty subsets; for instance, all three boundary edges and three vertices of the $2$-simplex $\{v_0, v_1, v_2\}$ are present in $\mathcal{F}$. Since the largest simplex in $\mathcal{F}$ has cardinality $3$, the dimension of the complex is $\dim(K) = 3 - 1 = 2$.

    Notice a crucial structural feature of $K$: although all three pairwise edges between $v_1$, $v_2$, and $v_3$ belong to $\mathcal{F}$, the subset $\{v_1, v_2, v_3\}$ is \emph{not} in $\mathcal{F}$. Consequently, while the canonical geometric realization $\|K\| \subseteq \R^4$ (pictured via a homeomorphic planar embedding in Figure~\ref{fig:example_complex}) fills in the solid triangle $\operatorname{\mathbf{conv}}(v_0, v_1, v_2)$ on the left, the right triangle bounded by $v_1$, $v_2$, and $v_3$ remains hollow (forming a $1$-dimensional \emph{topological hole}\footnote{In the language of algebraic topology, this ``hole'' corresponds to a non-trivial homology class in the first homology group, $H_1(K)$. It represents a $1$-cycle (a closed loop of edges) that does not bound any $2$-dimensional face within the complex.}).
\end{example}

\subsection{Nerve Theorem}\label{sec:nerve_thm}
The Mapper algorithm relies heavily on a topological construction called the \emph{nerve}, a specialized simplicial complex designed to record how a collection of sets intersects. Under appropriate contractibility assumptions, \emph{Nerve Theorems} guarantee that the topology of the nerve complex faithfully reflects the topology of the underlying space. This relationship serves as the theoretical bedrock of the Mapper pipeline.

\medskip
\noindent
Given a topological space $X$, a finite collection $\mathcal{U} = \{U_1, U_2, \dots, U_n\}$ of non-empty subsets is called a \emph{cover} of $X$ if
\[
    X = \bigcup_{i=1}^n U_i.
\]
If we further require that each $U_i$ is an open set, $\mathcal{U}$ is called an \dfn{open cover} of $X$. In Topological Data Analysis, a fundamental goal is to \emph{encode} the intersection patterns of $\mathcal{U}$ into a tractable combinatorial object. This translation is achieved through the following construction.

\begin{definition}[Nerve of a Cover]\label{def:nerve}
    Let $\mathcal{U} = \{U_1, \dots, U_n\}$ be a finite cover of $X$. The \dfn{nerve} of $\mathcal{U}$, denoted by $\mathbf{Nrv}(\mathcal{U})$, is the abstract simplicial complex $(V, \mathcal{F})$ defined as follows:
    \begin{itemize}
        \item The vertex set $V = \{1, \dots, n\}$ corresponds directly to the indices of the sets in $\mathcal{U}$.
        \item A finite subset $\sigma = \{i_0, i_1, \dots, i_s\} \subseteq V$ forms an $s$-simplex in $\mathcal{F}$ if and only if the corresponding sets share a non-empty common intersection:
        \[
            U_{i_0} \cap U_{i_1} \cap \cdots \cap U_{i_s} \neq \emptyset.
        \]
    \end{itemize}
\end{definition}

\noindent
Suppose the cover $\mathcal{U}$ forms a partition of $X$, corresponding naturally to a disjoint \emph{clustering} of the dataset. Because the intersection of any two distinct subsets in $\mathcal{U}$ is empty, the nerve $\mathbf{Nrv}(\mathcal{U})$ degenerates into a $0$-dimensional simplicial complex consisting entirely of isolated vertices, devoid of any higher-dimensional simplices. In the context of topological data analysis, this means the nerve yields no higher-order structural information, providing only a simple one-to-one correspondence between its vertices and the underlying disjoint clusters.

\begin{example}[Nerve of a Square Boundary]\label{ex:nerve_square}
    In Figure~\ref{fig:nerve_square}, the left panel displays a topological space $X$ (the boundary of a square, which is homeomorphic to the circle $S^1$) covered by a collection of four open sets. The cover consists of two horizontal sets ($U_1, U_2$ in red) and two vertical sets ($V_1, V_2$ in blue) that intersect at the four corners to form the purple regions.

    \begin{figure}[htbp]
        \centering
        \begin{tikzpicture}[scale=1.1]

            \fill[red, opacity=0.4, rounded corners=3mm] (-1.8, 1.2) rectangle (1.8, 1.8);
            \node[red!80!black, font=\bfseries] at (0, 2.1) {$U_1$};

            \fill[red, opacity=0.4, rounded corners=3mm] (-1.8, -1.8) rectangle (1.8, -1.2);
            \node[red!80!black, font=\bfseries] at (0, -2.1) {$U_2$};

            \fill[blue, opacity=0.4, rounded corners=3mm] (-1.8, -1.8) rectangle (-1.2, 1.8);
            \node[blue!80!black, font=\bfseries] at (-2.1, 0) {$V_1$};

            \fill[blue, opacity=0.4, rounded corners=3mm] (1.2, -1.8) rectangle (1.8, 1.8);
            \node[blue!80!black, font=\bfseries] at (2.1, 0) {$V_2$};

            \draw[->, very thick, shorten >= 5pt, shorten <= 5pt] (2.5, 0) -- (3.5, 0)
                node[midway, above, font=\small\bfseries] {$\mathbf{Nrv}(\mathcal{U})$};

            \begin{scope}[xshift=6cm]
                \draw[purple, ultra thick] (0, 1.5) -- (-1.5, 0);
                \draw[purple, ultra thick] (0, 1.5) -- (1.5, 0);
                \draw[purple, ultra thick] (0, -1.5) -- (-1.5, 0);
                \draw[purple, ultra thick] (0, -1.5) -- (1.5, 0);

                \fill[red] (0, 1.5) circle (4pt) node[above=4pt, font=\bfseries] {$U_1$};
                \fill[red] (0, -1.5) circle (4pt) node[below=4pt, font=\bfseries] {$U_2$};
                \fill[blue] (-1.5, 0) circle (4pt) node[left=4pt, font=\bfseries] {$V_1$};
                \fill[blue] (1.5, 0) circle (4pt) node[right=4pt, font=\bfseries] {$V_2$};
            \end{scope}

        \end{tikzpicture}
        \caption{A cover $\mathcal{U} = \{U_1, U_2, V_1, V_2\}$ of the boundary of a square (left) and its corresponding nerve complex (right). The nerve faithfully captures the $S^1$ topology of the underlying space.}
        \label{fig:nerve_square}
    \end{figure}
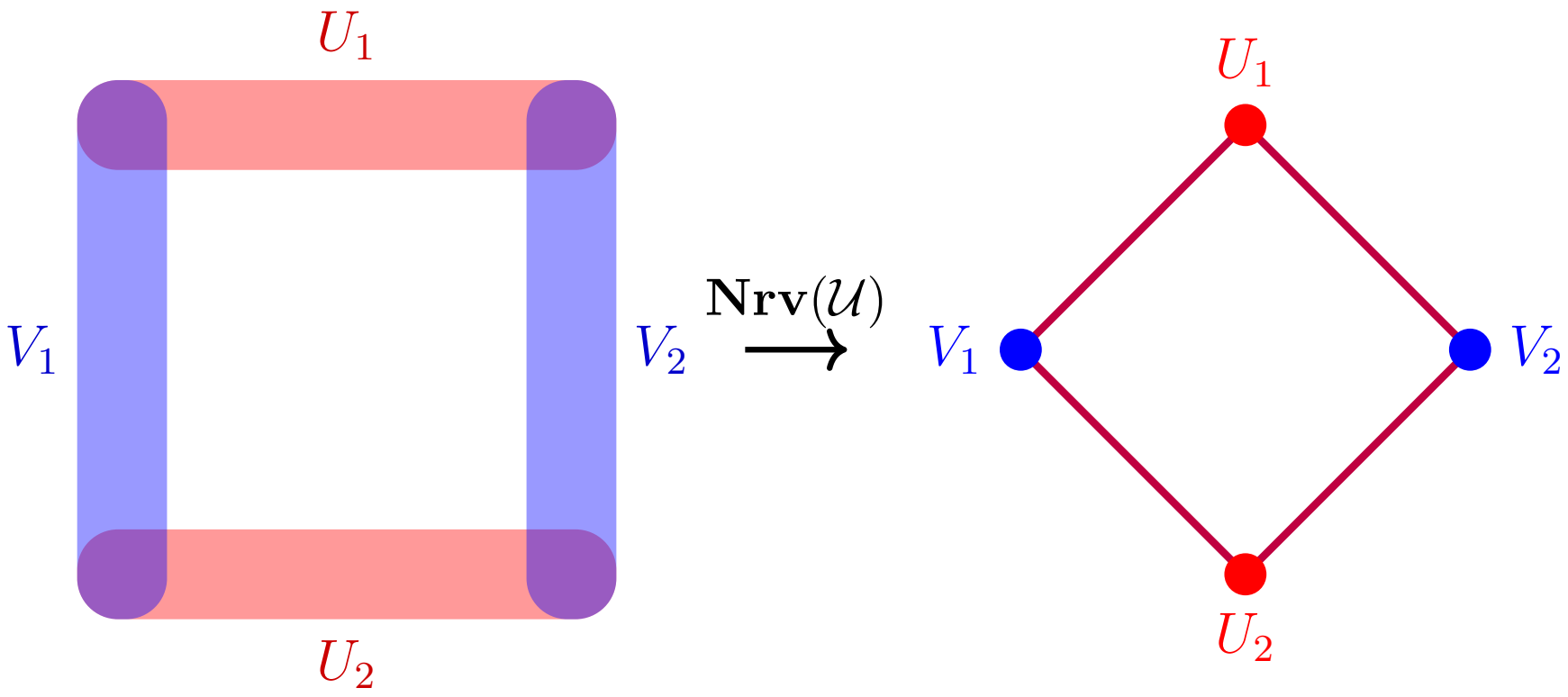
\end{example}

\noindent
In Example~\ref{ex:nerve_square}, one can visually verify that the original space $X$ is \emph{homotopy equivalent}\footnote{Two topological spaces $X$ and $Y$ are \emph{homotopy equivalent} (written $X \simeq Y$) if there exist continuous maps $f\colon X \to Y$ and $g\colon Y \to X$ such that $g \circ f$ and $f \circ g$ are continuously deformable (homotopic) to the identity maps $\mathrm{id}_X$ and $\mathrm{id}_Y$, respectively.} to the geometric realization of its nerve complex. As the following foundational theorem establishes, this correspondence holds whenever the cover is a \dfn{good cover}---namely, an open cover in which every non-empty finite intersection of sets is contractible.

\begin{theorem}[Nerve Theorem, {\cite[Lemma 4.6]{carlsson-vejdemo}}]\label{thm:nerve}
    Let $\mathcal{U} = \{U_1, \dots, U_n\}$ be an open cover of a topological space $X \subseteq \mathbb{R}^d$. If every non-empty finite intersection of these sets,
    \[
        U_{i_1} \cap U_{i_2} \cap \cdots \cap U_{i_s},
    \]
    is \emph{contractible} (meaning it is homotopy equivalent to a one-point space), then the underlying space $X$ is homotopy equivalent to the nerve complex $\mathbf{Nrv}(\mathcal{U})$. More precisely, there is a homotopy equivalence between $X$ and the geometric realization $\|\mathbf{Nrv}(\mathcal{U})\|$.
\end{theorem}

\begin{remark}[Historical Note]
    The concept of the nerve of a cover was originally introduced by Pavel Alexandrov in 1928 as a mechanism to approximate continuous topological spaces using discrete simplicial complexes~\cite{Alexandroff}. The foundational result linking the algebraic topology of the space to its nerve was proven by Jean Leray in 1945 for cohomology~\cite{Leray}. Shortly thereafter, in 1948, Karol Borsuk proved the first explicit \emph{homotopy} version of the Nerve Theorem~\cite{Borsuk}, establishing the geometric equivalence that underpins modern tools like the Mapper algorithm.
\end{remark}

\begin{example}[Failure of the Good Cover Condition]\label{ex:bad_cover}
    To see why the contractibility hypothesis in Theorem~\ref{thm:nerve} is essential, consider covering the unit circle $X = S^1$ with only two open arcs: an upper hemisphere $U_1$ and a lower hemisphere $U_2$ that overlap slightly near the equator (see Figure~\ref{fig:bad_cover}). Although $U_1$ and $U_2$ are individually contractible, their intersection $U_1 \cap U_2$ consists of two disjoint open intervals (one on the left and one on the right) and is therefore \emph{not} contractible. Because $U_1 \cap U_2 \neq \emptyset$, the nerve $\mathbf{Nrv}(\{U_1, U_2\})$ consists of two vertices connected by a single $1$-simplex ($\Delta_1$). Its geometric realization $\|\mathbf{Nrv}(\{U_1, U_2\})\|$ is homeomorphic to a closed line segment, which is contractible and thus \emph{not} homotopy equivalent to $S^1$.

    \begin{figure}[htbp]
        \centering
        \begin{tikzpicture}[scale=1.1, >=latex]

            \draw[thick, dashed, gray!70] (0, 0) circle (1.5);
            \node[gray!80!black, font=\small\bfseries] at (0, 0) {$X = S^1$};

            \draw[red, line width=12pt, opacity=0.4, line cap=round]
                (-18:1.5) arc (-18:198:1.5);
            \node[red!80!black, font=\bfseries] at (0, 2.05) {$U_1$};

            \draw[blue, line width=12pt, opacity=0.4, line cap=round]
                (162:1.5) arc (162:378:1.5);
            \node[blue!80!black, font=\bfseries] at (0, -2.05) {$U_2$};

            \node[purple!80!black, font=\footnotesize\bfseries, align=center] (int) at (-3.3, 0)
                {$U_1 \cap U_2$\\{\scriptsize (disconnected)}};
            \draw[->, thick, purple!80!black, shorten >=3pt] (int.east) to[bend left=15] (-1.65, 0.15);
            \draw[->, thick, purple!80!black, shorten >=3pt] (int.south east) to[bend right=35] (1.65, -0.15);

            \draw[->, very thick, shorten >= 5pt, shorten <= 5pt] (2.4, 0) -- (3.8, 0)
                node[midway, above, font=\small\bfseries] {$\mathbf{Nrv}(\mathcal{U})$}
                node[midway, below=2pt, font=\large] {$\not\simeq$};

            \begin{scope}[xshift=5.5cm]
                \draw[purple, ultra thick] (0, 1.3) -- (0, -1.3)
                    node[midway, right=6pt, font=\small\bfseries, purple!80!black] {$\Delta_1$ ($U_1 \cap U_2 \neq \emptyset$)};

                \fill[red] (0, 1.3) circle (4pt) node[above=4pt, font=\bfseries] {$U_1$};
                \fill[blue] (0, -1.3) circle (4pt) node[below=4pt, font=\bfseries] {$U_2$};
            \end{scope}

        \end{tikzpicture}
        \caption{A two-set open cover $\mathcal{U} = \{U_1, U_2\}$ of $S^1$ that violates the good cover condition (left) and its corresponding nerve complex $\mathbf{Nrv}(\mathcal{U}) \cong \Delta_1$ (right). Because the intersection $U_1 \cap U_2$ consists of two disjoint intervals and is not contractible, the nerve collapses the $1$-cycle into a contractible segment ($S^1 \not\simeq \Delta_1$).}
        \label{fig:bad_cover}
    \end{figure}
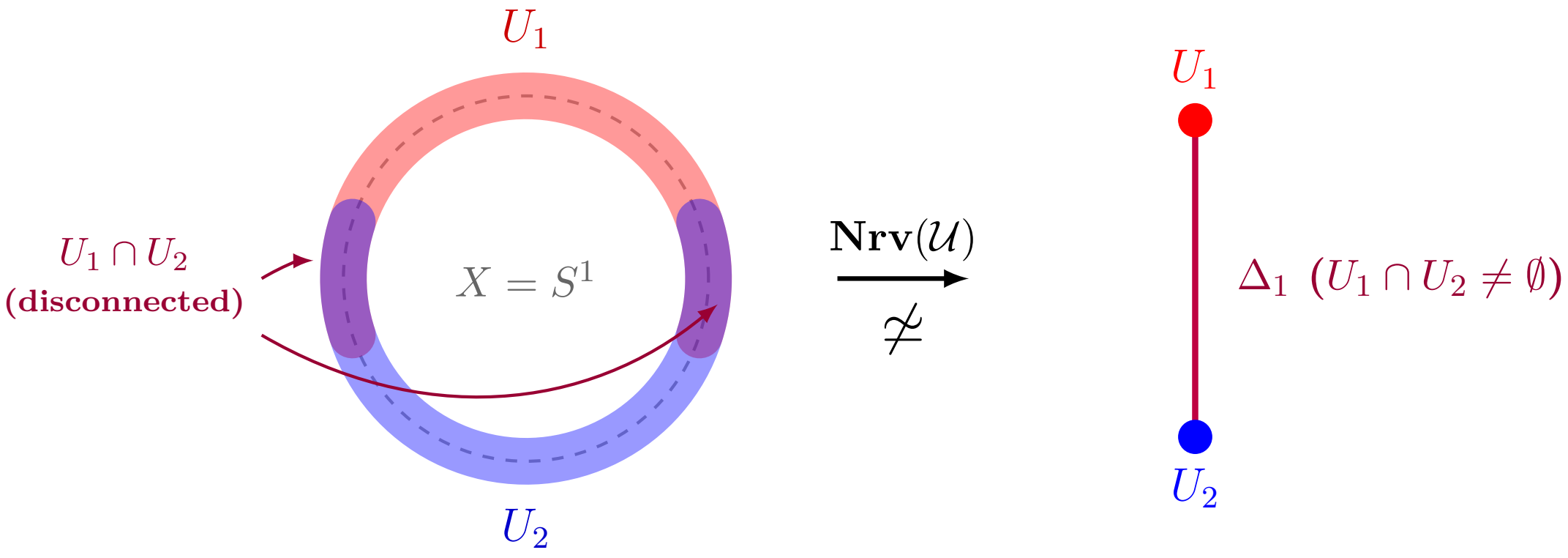
\end{example}

\subsection{Mapper Construction}\label{sec:mapper_alg}

A primary application of these simplicial models is the interactive exploration of high-dimensional \emph{point cloud data}. Given a point cloud $X$ equipped with a carefully chosen cover $\mathcal{U}$, the nerve $\mathbf{Nrv}(\mathcal{U})$ serves as a tractable combinatorial summary of the dataset's global shape. When the dimension of $\mathbf{Nrv}(\mathcal{U})$ is sufficiently low, it can be visualized in $\mathbb{R}^2$ or $\mathbb{R}^3$. Because each vertex in $\mathbf{Nrv}(\mathcal{U})$ corresponds to a specific spatial subset of $X$, this embedding acts as an interactive topological map, enabling users to seamlessly transition between macroscopic dataset structures and localized high-dimensional features.

\begin{definition}[Mapper Algorithm~\cite{Singh-mapper}]\label{def:mapper-alg}
    For a given dataset $X$, the \dfn{Mapper algorithm} constructs a combinatorial summary of the data's topology via a four-stage pipeline (illustrated for a planar point cloud in Figure~\ref{fig:mapper_pipeline}):
    \begin{enumerate}[label=(\arabic*)]
        \item \textbf{Filtering:} Select a continuous \emph{lens} (or \emph{filter}) function $f\colon X \to Y$ mapping the dataset into a lower-dimensional parameter space (typically $Y = \mathbb{R}^d$ for $d \in \{1, 2\}$).
        \item \textbf{Covering:} Construct a finite cover $\mathcal{U}$ of the image $f(X) \subseteq Y$, typically realized as a family of overlapping intervals or hypercubes.
        \item \textbf{Clustering:} For each cover element $U \in \mathcal{U}$, compute the pullback $f^{-1}(U)$ and partition it into disjoint clusters via a chosen clustering algorithm. Denote by $f^{*}(\mathcal{U})$ the refined cover of $X$ formed by the collection of all resulting clusters across all $U \in \mathcal{U}$.
        \item \textbf{Nerve Construction:} Define the \dfn{Mapper complex} of $X$ to be the nerve $\mathbf{Nrv}(f^{*}(\mathcal{U}))$. Restricting this complex to its $1$-skeleton yields the \dfn{Mapper graph}.
    \end{enumerate}
\end{definition}

\noindent
As shown in the rightmost panel of Figure~\ref{fig:mapper_pipeline}, the Mapper graph encodes the $0$-simplices of $\mathbf{Nrv}(f^{*}(\mathcal{U}))$ as \emph{vertices} (clusters) and the $1$-simplices as \emph{edges} (pairwise cluster intersections), in accordance with Definition~\ref{def:nerve}. While computationally lightweight, this $1$-dimensional truncation captures key topological invariants of $X$, alongside an important structural limitation:
\begin{itemize}
    \item \textbf{$0$-Dimensional Homology ($H_0$):} The \emph{connected components} of the Mapper graph summarize connectivity induced by the selected lens, cover, and clustering procedure. Their correspondence with the underlying space depends on the properties of the construction.
    \item \textbf{$1$-Dimensional Homology ($H_1$):} Closed loops in the Mapper graph (\emph{$1$-cycles}) reflect $1$-cycles in the full nerve $\mathbf{Nrv}(f^{*}(\mathcal{U}))$, but not every graph cycle signifies a true hole in $X$. Only $1$-cycles that are \emph{not boundaries}---that is, those representing non-zero homology classes in $H_1(X)$---correspond to genuine $1$-dimensional topological features.
\end{itemize}
Crucially, because the Mapper graph discards simplices of dimension $2$ and higher (such as filled $2$-simplices formed by triple intersections $V_i \cap V_j \cap V_k \neq \emptyset$), it cannot intrinsically distinguish between an essential topological loop and a $1$-boundary that would otherwise be filled in within the full complex $\mathbf{Nrv}(f^{*}(\mathcal{U}))$.

\medskip
\noindent
Moreover, as illustrated in Example~\ref{ex:bad_cover}, the clustering step may produce artifacts that violate the good cover condition---for instance, by merging disconnected regions or disrupting contractibility. In such cases, the topological correspondence between $X$ and the Mapper graph can break down. Nevertheless, when the refined cluster cover approximates a good cover, the Mapper graph can provide a reliable summary of the connectivity and $1$-dimensional structure of $X$.

\definecolor{mapperPink}{RGB}{214, 95, 168}
\definecolor{mapperPurple}{RGB}{126, 87, 194}
\definecolor{mapperBlue}{RGB}{84, 141, 196}
\definecolor{mapperGreen}{RGB}{35, 139, 69}
\definecolor{mapperOrange}{RGB}{240, 140, 0}

\begin{figure}[htbp]
    \centering
    \resizebox{\textwidth}{!}{%
    \begin{tikzpicture}[scale=1,
        >=latex,
        dot/.style={circle, fill=black, inner sep=0pt, minimum size=6.5pt},
        vnode/.style={circle, inner sep=0pt, minimum size=10pt},
        header/.style={align=center, font=\large},
        sublabel/.style={align=center, font=\large}
    ]

    \newcommand{\drawpointcloud}{
        \node[dot] at (-0.95, 3.55) {};
        \node[dot] at (-0.72, 3.10) {};
        \node[dot] at (-0.45, 2.60) {};
        \node[dot] at (0.95, 3.55) {};
        \node[dot] at (0.72, 3.10) {};
        \node[dot] at (0.45, 2.60) {};
        \node[dot] at (0, 2.15) {};
        \node[dot] at (0, 1.72) {};
        \node[dot] at (0, 1.25) {};
        \node[dot] at (0, 0.80) {};
        \node[dot] at (-0.35, 0.42) {};
        \node[dot] at (0.35, 0.42) {};
        \node[dot] at (-0.68, 0.02) {};
        \node[dot] at (0.68, 0.02) {};
        \node[dot] at (-0.92, -0.45) {};
        \node[dot] at (0.92, -0.45) {};
        \node[dot] at (-1.00, -0.95) {};
        \node[dot] at (1.00, -0.95) {};
        \node[dot] at (-0.88, -1.38) {};
        \node[dot] at (0.88, -1.38) {};
        \node[dot] at (-0.62, -1.78) {};
        \node[dot] at (0.62, -1.78) {};
        \node[dot] at (-0.32, -2.18) {};
        \node[dot] at (0.32, -2.18) {};
        \node[dot] at (0, -2.52) {};
        \node[dot] at (0, -2.95) {};
    }

    \node[header] at (2.0, 6.2) {(1) and (2)\\Choose lens function\\and cover};
    \node[header] at (7.8, 6.2) {(3)\\Cluster points in\\$f^{-1}(U)$ for each $U \in \mathcal{U}$};
    \node[header] at (12.4, 6.2) {(4)\\Construct\\Mapper Graph};

    \begin{scope}[xshift=0cm]
        \node[sublabel] at (0, 4) {\small point cloud\\ \small data $X$};
        \drawpointcloud

        \draw[->, thick] (1.15, 3.55) -- (2.55, 3.55);
        \draw[->, thick] (1.15, 2.95) -- (2.10, 2.95);
        \draw[->, thick] (1.15, 2.15) -- (2.55, 2.15);
        \draw[->, thick] (1.15, 1.25) -- (2.10, 1.25);
        \draw[->, thick] (1.15, 0.42) -- (2.10, 0.42);
        \draw[->, thick] (1.15, -0.45) -- (2.48, -0.45);
        \draw[->, thick] (1.15, -1.38) -- (2.18, -1.38);
        \draw[->, thick] (1.15, -2.18) -- (1.78, -2.18);
        \draw[->, thick] (1.15, -2.95) -- (2.92, -2.95);

        \node[sublabel] at (1.8, -4.1) {\small lens function\\ \small $f\colon X \to \mathbb{R}$};

        \fill[mapperPink!75]   (3.12, 2.35) rectangle (3.26, 3.95);
        \fill[mapperPurple!80] (2.94, 1.50) rectangle (3.08, 2.85);
        \fill[mapperBlue!55]   (3.12, -0.15) rectangle (3.26, 1.90);
        \fill[mapperGreen!65]  (2.94, -1.95) rectangle (3.08, 0.25);
        \fill[mapperOrange!65] (3.12, -3.40) rectangle (3.26, -1.50);

        \draw[->, line width=2.2pt] (3.40, -3.40) -- (3.40, 4.25);
        \node[sublabel] at (4.1, 0.6) {cover\\$\mathcal{U}$};
    \end{scope}

    \draw[->, line width=2.5pt] (4.9, 0.7) -- (5.8, 0.7);

    \begin{scope}[xshift=7.9cm]
        \fill[mapperPink!35, rounded corners=8pt]   (-1.32, 2.25) rectangle (1.32, 3.85);
        \fill[mapperPurple!35, rounded corners=8pt] (-0.96, 1.50) rectangle (0.96, 2.80);
        \fill[mapperBlue!28, rounded corners=8pt]   (-1.25, -0.20) rectangle (1.25, 1.92);
        \fill[mapperGreen!24, rounded corners=8pt]  (-1.42, -1.98) rectangle (1.42, 0.22);
        \fill[mapperOrange!32, rounded corners=8pt] (-1.28, -3.35) rectangle (1.28, -1.50);

        \drawpointcloud

        \draw[mapperPink!80!black, very thick, rotate around={28:(-0.70, 3.08)}]
            (-0.70, 3.08) ellipse (0.30cm and 0.68cm);
        \draw[mapperPink!80!black, very thick, rotate around={-28:(0.70, 3.08)}]
            (0.70, 3.08) ellipse (0.30cm and 0.68cm);
        \draw[mapperPurple!85!black, very thick]
            (0.0, 2.18) ellipse (0.76cm and 0.58cm);
        \draw[mapperBlue!70!black, very thick]
            (0.0, 0.85) ellipse (0.96cm and 1.02cm);
        \draw[mapperGreen, very thick]
            (-0.38, 0.18) -- (-0.92, 0.18)
            .. controls (-1.32, -0.45) and (-1.32, -1.35) ..
            (-0.92, -1.92) -- (-0.38, -1.92) -- cycle;
        \draw[mapperGreen, very thick]
            (0.38, 0.18) -- (0.92, 0.18)
            .. controls (1.32, -0.45) and (1.32, -1.35) ..
            (0.92, -1.92) -- (0.38, -1.92) -- cycle;
        \draw[mapperOrange!90!black, very thick]
            (0.0, -2.36) ellipse (0.92cm and 0.82cm);
    \end{scope}

    \draw[->, line width=2.5pt] (9.8, 0.7) -- (10.7, 0.7)
        node[midway, above, font=\small\bfseries] {$\mathbf{Nrv}(f^{*}(\mathcal{U}))$};

    \begin{scope}[xshift=12.5cm]
        \node[sublabel] at (-0.1, 4.0) {\small clusters $\{V_j\}_j$\\ \small become vertices};

        \coordinate (vPinkL)  at (-0.85, 3.10);
        \coordinate (vPinkR)  at (0.85, 3.10);
        \coordinate (vPurple) at (0.0, 2.05);
        \coordinate (vBlue)   at (0.0, 0.85);
        \coordinate (vGreenL) at (-0.90, -0.85);
        \coordinate (vGreenR) at (0.90, -0.85);
        \coordinate (vOrange) at (0.0, -2.40);

        \draw[very thick] (vPinkL)  -- (vPurple);
        \draw[very thick] (vPinkR)  -- (vPurple);
        \draw[very thick] (vPurple) -- (vBlue);
        \draw[very thick] (vBlue)   -- (vGreenL);
        \draw[very thick] (vBlue)   -- (vGreenR);
        \draw[very thick] (vGreenL) -- (vOrange);
        \draw[very thick] (vGreenR) -- (vOrange);

        \node[vnode, fill=mapperPink]   at (vPinkL) {};
        \node[vnode, fill=mapperPink]   at (vPinkR) {};
        \node[vnode, fill=mapperPurple] at (vPurple) {};
        \node[vnode, fill=mapperBlue]   at (vBlue) {};
        \node[vnode, fill=mapperGreen]  at (vGreenL) {};
        \node[vnode, fill=mapperGreen]  at (vGreenR) {};
        \node[vnode, fill=mapperOrange] at (vOrange) {};

        \node[sublabel] at (-0.05, -4.2) {\small add an edge\\ \small between $V_j, V_k$\\ \small if $V_j \cap V_k \neq \varnothing$};
    \end{scope}

    \end{tikzpicture}%
    }
    \caption{Overview of the Mapper algorithm on a bifurcated loop dataset: (1)--(2) A point cloud $X$ is projected to $\mathbb{R}$ via a lens function $f\colon X \to \mathbb{R}$ equipped with an open cover $\mathcal{U}$. (3) Points within each pullback $f^{-1}(U)$ are clustered to form the refined cover $f^{*}(\mathcal{U})$. (4) The resulting Mapper graph $\mathbf{Nrv}(f^{*}(\mathcal{U}))$ recovers both the upper bifurcation and the lower $1$-cycle.}
    \label{fig:mapper_pipeline}
\end{figure}
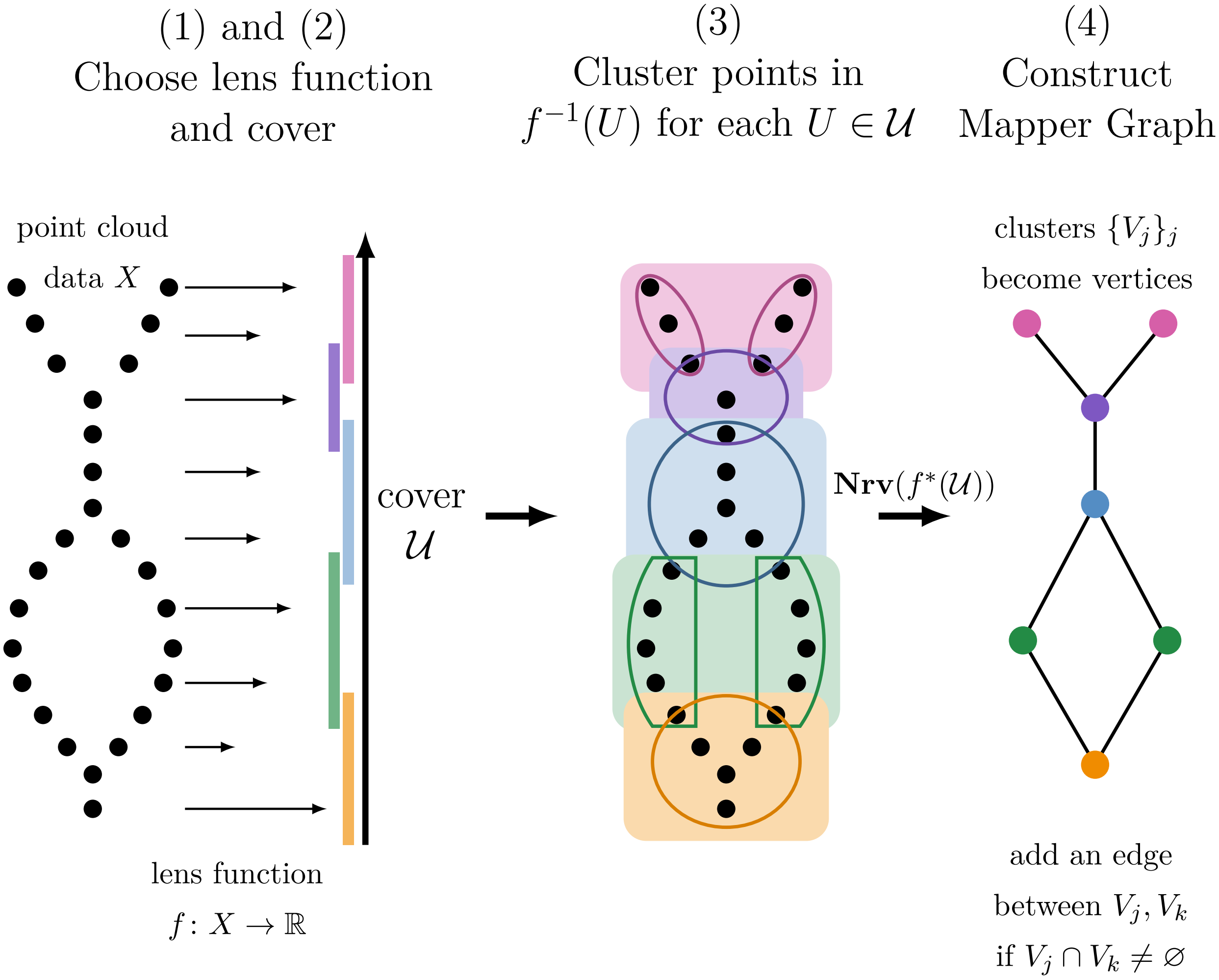


\section{Mapper Implementation: A Novel RAG Algorithm}\label{sec:stage_one}

In the first stage of our proposed algorithm, we define the following structural components for the Mapper construction outlined in Definition~\ref{def:mapper-alg}.
\begin{enumerate}[label=(\arabic*)]
    \item \textbf{Segmentation:} We define the base dataset $X$ as a collection of text chunks obtained through \textbf{atomic segmentation}. These chunks can be determined by semantic boundaries, such as question-and-answer pairs, with each chunk represented by an embedding (as illustrated in Figure~\ref{fig:chuncks-spanish}). However, semantic segmentation is not strictly required; alternative boundaries can be defined based on symbols, line breaks, or other structural markers depending on the data.

    \begin{figure}[ht!]
        \centering
        \includegraphics[width=.8\linewidth]{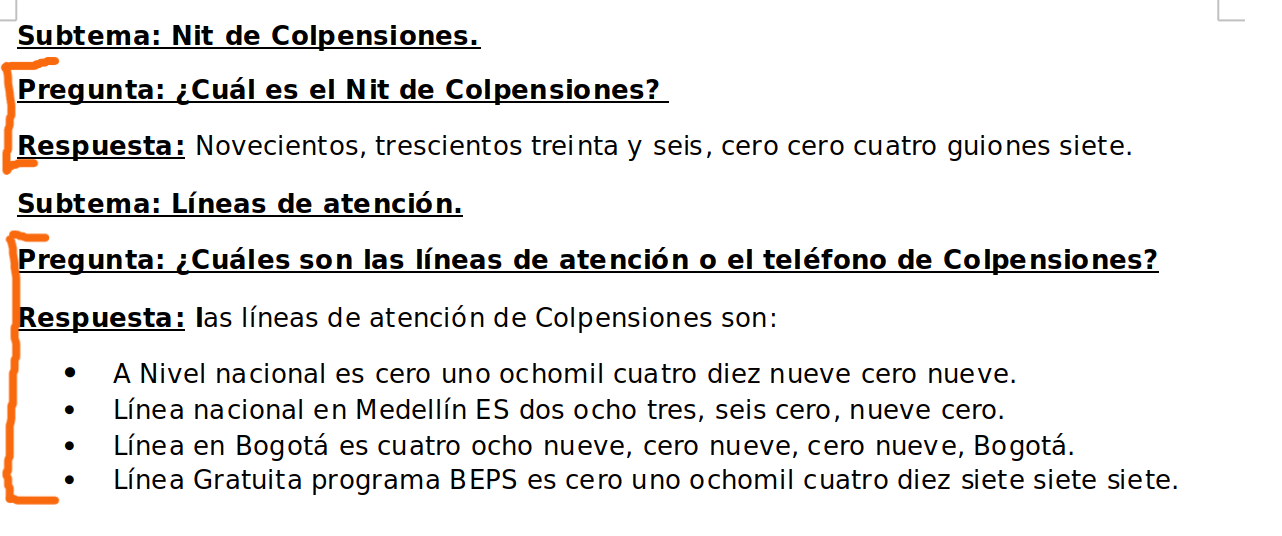}
        \caption{Chunk segmentation based on semantic boundaries.}
        \label{fig:chuncks-spanish}
    \end{figure}

    \item \textbf{Filter Function (Lens):} Ideally, our filter function is defined as $F\colon X \to \mathbb{R}^{d+1}$, where $d$ denotes the number of principal components selected via \textbf{Principal Component Analysis\footnote{PCA is an orthogonal linear transformation that projects high-dimensional data into a lower-dimensional subspace. In this pipeline, it maps dense semantic embeddings onto a new coordinate system such that the greatest variance by any projection lies on the first coordinate (the first principal component), structurally summarizing the data with minimal information loss.} (PCA)} required to reach a cumulative explained variance of 20\%, and the additional coordinate represents the sequential position of each chunk within the document. However, to ensure computational efficiency and accommodate hardware memory constraints, our current implementation utilizes only the first principal component. Consequently, the applied filter function is restricted to a $2$-dimensional projection $F\colon X \to \mathbb{R}^{2}$, given explicitly for each chunk $x \in X$ by
    \[
        F(x) = \big( \operatorname{pos}(x), \, \operatorname{PC}_1(x) \big),
    \]
    where $\operatorname{pos}(x)$ is the chunk's sequential position in the document and $\operatorname{PC}_1(x)$ is the first principal component of its embedding.

    \item \textbf{Cover:} Our algorithm leverages the \texttt{tdamapper} Python library~\cite{simi_2024_14194667}. We consider three different covering strategies with hyperparameters selected based on the \emph{topological persistence} results presented in Figure~\ref{fig:betti-relations}:
    \begin{itemize}
        \item \emph{$k$-nearest neighbors ($k$NN)} cover, with $k \in \{3, 7, 11, 15, 25\}$.
        \item \emph{Ball cover}, with the radius parameter $r \in \{0.279, 0.328, 0.378, 0.428, 0.478\}$.
        \item \emph{Cubical cover}, with the overlap parameter set to $\{0.278, 0.411, 0.5\}$.
    \end{itemize}

    \item \textbf{Clustering:} We use \textbf{agglomerative clustering} as the
    clustering algorithm. Although our framework also supports DBSCAN, the
    experiments reported here use only the agglomerative approach. This choice is
    motivated by Vejdemo-Johansson (2025)~\cite{vejdemojohansson2025kmeans}, who
    showed that methods relying on a fixed number of clusters (such as $k$-means)
    can introduce arbitrary topological distortions: forcing an artificial number
    of clusters can generate spurious cycles when fragments are incorrectly
    reconnected across adjacent cover elements.

    We therefore use agglomerative clustering with a distance threshold rather
    than a fixed number of clusters, so that the number of clusters in each cover
    element is determined by the data. Clustering uses \texttt{metric="cosine"}
    and \texttt{linkage="average"}, since cosine similarity is the standard
    measure of semantic proximity between text embeddings.
    In a preliminary experiment the distance threshold was set to $0.3$. With
    multilingual-e5-large, however, this value exceeds almost all inter-sentence
    distances (median $0.16$ to $0.18$; only $0.2\%$ of pairs exceed $0.3$), so
    clustering was effectively disabled: Mapper produced the same 194 nodes with
    or without clustering, partitioning the text almost entirely by position. We
    therefore calibrated the threshold to the distance distribution induced by
    e5, searching $\theta\in\{0.10, 0.12, 0.15, 0.18\}$ on the calibration half
    of the queries (Section~\ref{sec:results}). The selected values were
    $\theta=0.10$ for $M_1$ and $M_2$ and $\theta=0.18$ for $M_4$.

    The concentration of e5 similarities in a narrow range also affected
    graph-based retrieval. The ten most similar chunks for a query typically
    score between $0.83$ and $0.90$. With an expansion weight of $0.9$, a
    one-hop neighbor therefore received a score of about
    $0.9 \times 0.89 \approx 0.80$, below the similarity of every seed, so it
    almost never entered the ranking and the topological retriever returned the
    same results as similarity search. We therefore also calibrated the expansion
    weight, the number of hops, and the number of seeds on the calibration half
    (Table~\ref{tab:retrieval-budget}); the graph results reported in
    Section~\ref{sec:equal-budget} use these calibrated values.
\end{enumerate}

\section{Metric Measurements}

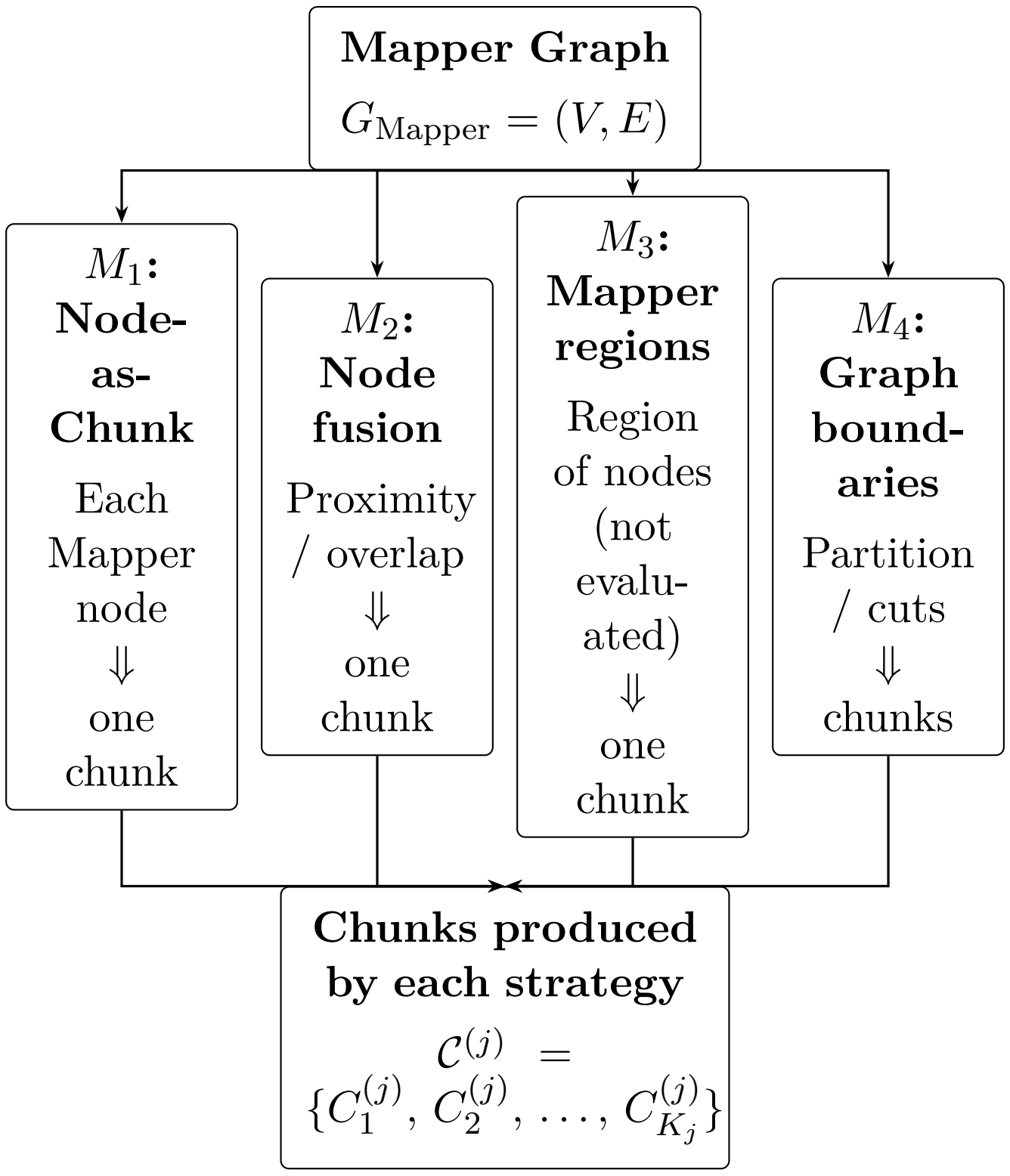
\begin{figure}[htbp]
    \centering
    \begin{tikzpicture}[
        scale=1, transform shape,
        font=\small,
        box/.style={draw, rounded corners=2pt, align=center, inner sep=6pt,
                    text width=1.6cm, minimum height=1.1cm},
        wide/.style={draw, rounded corners=2pt, align=center, inner sep=6pt},
        arr/.style={-{Stealth[length=1.5mm]}, semithick}
    ]
    \node[box] (m1) {\textbf{$M_1$: Node-as-Chunk}\\[4pt]
        Each Mapper node\\ $\Downarrow$\\ one chunk};
    \node[box, right=0.2cm of m1] (m2) {\textbf{$M_2$: Node fusion}\\[4pt]
        Proximity / overlap\\ $\Downarrow$\\ one chunk};
    \node[box, right=0.2cm of m2] (m3) {\textbf{$M_3$: Mapper regions}\\[4pt]
        Region of nodes (not evaluated)\\ $\Downarrow$\\ one chunk};
    \node[box, right=0.2cm of m3] (m4) {\textbf{$M_4$: Graph boundaries}\\[4pt]
        Partition / cuts\\ $\Downarrow$\\ chunks};

    \coordinate (midtop) at ($(m1.north)!0.5!(m4.north)$);
    \node[wide, text width=3cm, minimum height=0.3cm, above=0.7cm of midtop] (top)
        {\textbf{Mapper Graph}\\[4pt] $G_{\mathrm{Mapper}} = (V, E)$};

    \coordinate (midbot) at ($(m1.south)!0.5!(m4.south)$);
    \node[wide, text width=3.5cm, minimum height=0.5cm, below=0.9cm of midbot] (bottom)
        {\textbf{Chunks produced by each strategy}\\[4pt]
         $\mathcal{C}^{(j)} = \{C_1^{(j)},\, C_2^{(j)},\, \ldots,\, C_{K_j}^{(j)}\}$};

    \foreach \n in {m1,m2,m3,m4}{%
        \draw[arr] (top.south) -| (\n.north);
        \draw[arr] (\n.south) |- (bottom.north);
    }

    \end{tikzpicture}
    \caption{Chunking strategies derived from the Mapper graph.}
    \label{fig:mapper-chunking}
\end{figure}

During the second stage, the primary objective is to determine how to integrate a newly processed text chunk into the existing Mapper graph. To address this, we consider four potential integration paths, which are illustrated in Figure~\ref{fig:mapper-chunking}.

For $M_{1}$, we assume that each new chunk corresponds to a node in the Mapper graph. Because Stage~1 uses a segmentation based on semantic boundaries (\textbf{atomic segmentation}), the resulting chunks can be considered merges of these initial semantic segments; however, some chunks may contain duplicate or overlapping fragments.

For $M_{2}$, we employ the Jaccard similarity coefficient, which serves as a
node-similarity score for link prediction~\cite{libennowell2007link}, where it
is calculated over neighborhood sets according to the principle that two nodes are
more closely related when their feature sets overlap substantially. It is
defined as
\begin{equation*}
    J(E_{1},E_{2}) = \frac{|E_{1} \cap E_{2}|}{|E_{1} \cup E_{2}|},
    \qquad
    E_{1}, E_{2} \subseteq \{1,\dots,n\},
\end{equation*}
where $E_{1}$ and $E_{2}$ are the sets of indices of the atomic units covered
by two adjacent Mapper nodes. This interpretation transfers directly to our
setting: taking the features of a Mapper node to be the units it covers rather
than its graph neighbors, $J(E_{1},E_{2})$ is the probability that a unit drawn
at random from those covered by either node is covered by both, which is
exactly the quantity $M_{2}$ needs in order to decide whether the cover has
split a single region of the corpus into two.

We establish an overlap threshold of $0.3$, so that two nodes are considered
to overlap sufficiently when
\begin{equation*}
    J(E_{1},E_{2}) \geq \tau = 0.3.
\end{equation*}
If this condition is satisfied, the two nodes merge into a single chunk.

For $M_{4}$, the construction preserves contextual continuity by traversing
the document in reading order. We define the atomic segmentation of a
document $d$ as the ordered sequence
\[
    \operatorname{split}(d) = \langle n_{0}, n_{1}, \ldots, n_{j} \rangle,
\]
where $n_{i}$ denotes the $i$-th atomic unit and the index reflects its
position in the text, so that $n_{i}$ precedes $n_{i+1}$ for every $i < j$.
This order is inherent to the document and is what $M_{4}$ exploits. We therefore
define the cuts (or boundaries) as follows.

Each node is associated with an index structure, for instance:
\begin{align*}
E_{1} &= [n_{0},n_{1},n_{2},n_{3},n_{4},n_{5},n_{8},n_{9},n_{10},n_{11},n_{12},n_{13},n_{20},n_{21},n_{22},n_{23}], \\
E_{2} &= [n_{4},n_{5},n_{7},n_{8},n_{9},n_{10},n_{15},n_{16},n_{17},n_{18},n_{19},n_{23},n_{24},n_{25}].
\end{align*}
We require each new chunk to follow a contiguous sequence of indices; that is,
we split every node into maximal runs of consecutive integers and merge any
overlapping runs across nodes, yielding:
\begin{align*}
C_{1} &= [n_{0},n_{1},n_{2},n_{3},n_{4},n_{5}], \\
C_{2} &= [n_{7},n_{8},n_{9},n_{10},n_{11},n_{12},n_{13}], \\
C_{3} &= [n_{15},n_{16},n_{17},n_{18},n_{19}], \\
C_{4} &= [n_{20},n_{21},n_{22},n_{23},n_{24},n_{25}].
\end{align*}
Then we obtain $\mathcal{C} = \{C_1, C_2, C_3, C_4\}$.
We adopt this formulation because $M_{1}$ and $M_{2}$ do not preserve that
order: a Mapper node may group units drawn from distant parts of the document,
so the chunks they produce need not correspond to contiguous spans, and they
carry no ordering among themselves.

Strategy $M_3$ is included as a conceptual alternative in Figure~\ref{fig:mapper-chunking}, but it was not implemented or evaluated in the experiments reported here.

\subsection{Evaluation Criteria}
Let $\mathcal{U}$ be the set of 1{,}733 atomic units (sentences) and $Q$ the set of
evaluation queries. For each query $q\in Q$, let $G_q\subseteq\mathcal{U}$ be
its set of relevant (gold) units. A retriever returns a ranked list of chunks
$c_1(q),\dots,c_k(q)$, where each chunk is a set of units. The set of
\emph{distinct} units delivered to the generator is
\begin{equation}
  U_k(q) \;=\; \bigcup_{i=1}^{k} c_i(q).
  \label{eq:delivered-units}
\end{equation}
Since overlapping chunks may repeat units, $U_k(q)$ counts each unit once.
Precision, recall, and $F_1$ are defined at the unit level:
\begin{align}
  P_u(q) &= \frac{|U_k(q)\cap G_q|}{|U_k(q)|}, \label{eq:pu}\\[2pt]
  R_u(q) &= \frac{|U_k(q)\cap G_q|}{|G_q|}, \label{eq:ru}\\[2pt]
  F_1^u(q) &=
  \begin{cases}
    \dfrac{2\,P_u(q)\,R_u(q)}{P_u(q)+R_u(q)} & \text{if } P_u(q)+R_u(q)>0,\\[6pt]
    0 & \text{otherwise.}
  \end{cases} \label{eq:f1u}
\end{align}
For the reciprocal rank, a chunk counts as a hit if it contains at least one
relevant unit. Let
\begin{equation}
  r_q \;=\; \min\{\, i\le k \;:\; c_i(q)\cap G_q \neq \emptyset \,\},
  \qquad
  \mathrm{RR}(q) =
  \begin{cases}
    1/r_q & \text{if such an } i \text{ exists},\\
    0 & \text{otherwise.}
  \end{cases}
  \label{eq:rr}
\end{equation}
All metrics are macro-averaged over queries:
\begin{equation}
  P_u = \frac{1}{|Q|}\sum_{q\in Q} P_u(q),\quad
  R_u = \frac{1}{|Q|}\sum_{q\in Q} R_u(q),\quad
  F_1^u = \frac{1}{|Q|}\sum_{q\in Q} F_1^u(q),\quad
  \mathrm{MRR} = \frac{1}{|Q|}\sum_{q\in Q} \mathrm{RR}(q).
  \label{eq:macro}
\end{equation}
Note that $F_1^u$ is the mean of per-query $F_1$ values, not the harmonic mean
of $P_u$ and $R_u$. Finally, the context cost is the mean number of distinct
units delivered,
\begin{equation}
  \mathrm{Ctx} \;=\; \frac{1}{|Q|}\sum_{q\in Q} |U_k(q)|.
  \label{eq:ctx}
\end{equation}
Precision is measured on units rather than chunks because chunk-level precision
($|\{i : c_i(q)\cap G_q\neq\emptyset\}|/k$) rises mechanically with chunk
size: a larger chunk is more likely to contain some relevant unit, regardless
of how much irrelevant text it carries.

\subsection{Results}\label{sec:results}

All results are computed on the 320 test queries (from the 640 gold queries
split evenly into calibration and test sets), over a Spanish-language corpus of
1{,}733 atomic units (sentences); full dataset documentation, preprocessing
scripts, and experimental configurations are available in the project
repository~\cite{diazmorera2026tdarag}.
\begin{table}[htbp]
\centering
\footnotesize
\caption{Chunking configurations evaluated. All methods segment the same
1{,}733 atomic units; Mapper parameters were selected by calibration (see
note).}
\label{tab:configs}
\begin{tabular}{l l r r r}
\toprule
Method & Parameters & Chunks & Units/chunk & Red. \\
\midrule
Fixed 1 & 1 unit per chunk & 1{,}733 & 1.00 & 1.00 \\
Fixed 3 & 3 units per chunk & 578 & 3.00 & 1.00 \\
Semantic p50 & breakpoint percentile 50 & 867 & 2.00 & 1.00 \\
$M_1$ & $k$NN cover $n{=}7$, $\theta{=}0.10$, $w_{\mathrm{pos}}{=}3.0$ & 2{,}903 & 1.07 & 1.79 \\
$M_2$ & $k$NN cover $n{=}7$, $\theta{=}0.10$, $w_{\mathrm{pos}}{=}3.0$, $\tau{=}0.3$ & 2{,}050 & 1.09 & 1.29 \\
$M_4$ & ball cover $r{=}0.5$, $\theta{=}0.18$, $w_{\mathrm{pos}}{=}1.0$ & 357 & 4.85 & 1.00 \\
\bottomrule
\end{tabular}

\vspace{4pt}
\begin{minipage}{0.92\textwidth}
\footnotesize
\textit{Note.} $\theta$: agglomerative clustering threshold (cosine distance,
average linkage); $w_{\mathrm{pos}}$: weight of the positional coordinate in
the lens; $\tau$: Jaccard overlap threshold for merging nodes in $M_2$.
\emph{Red.} is the redundancy factor (emitted units / distinct units),
computed as chunks $\times$ units per chunk / 1{,}733; $1.00$ denotes a
partition. The 640 gold queries were randomly split in half (seed 42). Every family
(fixed size 1--5 units, semantic percentile 50--95, and $M_1$, $M_2$, $M_4$
over $\theta\in\{0.10,0.12,0.15,0.18\}$, $w_{\mathrm{pos}}\in\{1,3\}$, and
their cover parameters) was tuned on the calibration half by maximizing mean
$R_u$ over the four token budgets of Table~\ref{tab:retrieval-budget}, with
similarity retrieval. All results reported here use only the other 320
queries.
\end{minipage}
\end{table}

\subsection{Retrieval at Fixed \texorpdfstring{$k$}{k}}

Table~\ref{tab:retrieval-k} reports unit-level retrieval for
$k\in\{1,3,5,10\}$. Fixed~1 obtains the highest MRR at every $k$ (from
$0.481$ at $k=1$ to $0.571$ at $k=10$). For $k\geq 3$, $M_1$ obtains the
highest unit precision and $F_1^u$ while delivering fewer distinct units than
Fixed~1 (e.g., $4.5$ against $5.0$ at $k=5$), at the cost of lower recall and
MRR. Comparisons at fixed $k$ do not hold context constant: at $k=5$, $M_4$
delivers $34.0$ units and Fixed~1 delivers $5.0$.

\begin{table}[ht]
\centering
\footnotesize
\setlength{\tabcolsep}{4pt}
\caption{Unit-level retrieval at fixed $k$ over 320 queries (metrics defined
in Eqs.~\eqref{eq:pu}--\eqref{eq:ctx}). Bold marks the best value per column
within each $k$.}
\label{tab:retrieval-k}
\begin{tabular}{l r rrrr r}
\toprule
Method & $k$ & $P_u$ & $R_u$ & $F_1^u$ & MRR & Ctx. \\
\midrule
Fixed 1 & 1 & \textbf{0.481} & 0.275 & \textbf{0.324} & \textbf{0.481} & 1.0 \\
Fixed 3 & 1 & 0.207 & 0.303 & 0.227 & 0.381 & 3.0 \\
Semantic p50 & 1 & 0.299 & \textbf{0.345} & 0.274 & 0.434 & 3.9 \\
$M_1$ & 1 & 0.437 & 0.278 & 0.305 & 0.466 & 1.3 \\
$M_2$ & 1 & 0.437 & 0.278 & 0.305 & 0.466 & 1.3 \\
$M_4$ & 1 & 0.125 & 0.284 & 0.154 & 0.328 & 6.1 \\
\addlinespace
Fixed 1 & 3 & 0.223 & 0.372 & 0.257 & \textbf{0.542} & 3.0 \\
Fixed 3 & 3 & 0.112 & 0.471 & 0.171 & 0.466 & 9.0 \\
Semantic p50 & 3 & 0.099 & \textbf{0.481} & 0.151 & 0.508 & 13.1 \\
$M_1$ & 3 & \textbf{0.282} & 0.347 & \textbf{0.268} & 0.507 & 2.7 \\
$M_2$ & 3 & 0.222 & 0.373 & 0.247 & 0.525 & 3.5 \\
$M_4$ & 3 & 0.056 & 0.463 & 0.095 & 0.420 & 20.1 \\
\addlinespace
Fixed 1 & 5 & 0.158 & 0.418 & 0.212 & \textbf{0.557} & 5.0 \\
Fixed 3 & 5 & 0.081 & 0.544 & 0.134 & 0.485 & 15.0 \\
Semantic p50 & 5 & 0.064 & 0.536 & 0.107 & 0.525 & 21.7 \\
$M_1$ & 5 & \textbf{0.192} & 0.387 & \textbf{0.228} & 0.520 & 4.5 \\
$M_2$ & 5 & 0.150 & 0.414 & 0.199 & 0.537 & 5.7 \\
$M_4$ & 5 & 0.039 & \textbf{0.557} & 0.071 & 0.444 & 34.0 \\
\addlinespace
Fixed 1 & 10 & 0.096 & 0.493 & 0.151 & \textbf{0.571} & 10.0 \\
Fixed 3 & 10 & 0.050 & 0.658 & 0.090 & 0.501 & 30.0 \\
Semantic p50 & 10 & 0.033 & 0.596 & 0.061 & 0.535 & 43.8 \\
$M_1$ & 10 & \textbf{0.116} & 0.454 & \textbf{0.171} & 0.532 & 8.4 \\
$M_2$ & 10 & 0.091 & 0.476 & 0.143 & 0.549 & 10.9 \\
$M_4$ & 10 & 0.023 & \textbf{0.678} & 0.044 & 0.459 & 70.1 \\
\bottomrule
\end{tabular}

\vspace{4pt}
\begin{minipage}{0.92\textwidth}
\footnotesize
\textit{Note.} Comparisons at fixed $k$ are not comparisons at equal cost:
at $k=5$, $M_4$ delivers $34.0$ distinct units against $5.0$ for Fixed~1. See
Table~\ref{tab:retrieval-budget} for equal-budget results.
\end{minipage}
\end{table}

\subsection{Retrieval at Equal Token Budget}\label{sec:equal-budget}

Table~\ref{tab:retrieval-budget} fixes the token budget. With similarity
retrieval, Fixed~1 has the highest recall at 256 and 512 tokens ($0.442$ and
$0.522$) and Fixed~3 at 1{,}024 and 2{,}048 tokens ($0.625$ and $0.738$).
$M_1$ is close to Fixed~1 at small budgets ($0.429$ at 256 tokens), whereas
$M_4$, whose chunks are larger, is lowest at 256 tokens ($0.234$) and
converges with the other methods at 2{,}048 tokens ($0.656$).

Expanding the retrieved set along a graph benefits the baselines but not the
Mapper methods. With positional adjacency, Fixed~1 rises from $0.442$ to
$0.559$ at 256 tokens and from $0.677$ to $0.819$ at 2{,}048 tokens. With the
Mapper graph, $M_1$ goes from $0.429$ to $0.421$ at 256 tokens and $M_4$ is
unchanged. In this corpus, the Mapper graph therefore adds no retrieval
signal beyond direct similarity of e5 embeddings.

\begin{table}[htbp]
\centering
\footnotesize
\setlength{\tabcolsep}{4pt}
\caption{Unit recall $R_u$ at equal token budget $B$, without and with
graph-based expansion of the retrieved set, and median tokens until the
first relevant unit. Bold marks the best value per column.}
\label{tab:retrieval-budget}
\begin{tabular}{l rrrr rrrr r}
\toprule
 & \multicolumn{4}{c}{Similarity only} & \multicolumn{4}{c}{With graph expansion} & Tokens to \\
\cmidrule(lr){2-5}\cmidrule(lr){6-9}
Method & 256 & 512 & 1024 & 2048 & 256 & 512 & 1024 & 2048 & first hit \\
\midrule
Fixed 1 & \textbf{0.442} & \textbf{0.522} & 0.605 & 0.677 & \textbf{0.559} & \textbf{0.658} & \textbf{0.737} & \textbf{0.819} & \textbf{72} \\
Fixed 3 & 0.403 & 0.509 & \textbf{0.625} & \textbf{0.738} & 0.401 & 0.539 & 0.700 & 0.791 & 302 \\
Semantic p50 & 0.376 & 0.486 & 0.581 & 0.646 & 0.433 & 0.548 & 0.651 & 0.761 & 314 \\
$M_1$ & 0.429 & 0.513 & 0.583 & 0.652 & 0.421 & 0.506 & 0.581 & 0.653 & 92 \\
$M_2$ & 0.429 & 0.513 & 0.583 & 0.653 & 0.415 & 0.503 & 0.570 & 0.656 & 96.5 \\
$M_4$ & 0.234 & 0.416 & 0.528 & 0.656 & 0.234 & 0.415 & 0.528 & 0.656 & 684 \\
\bottomrule
\end{tabular}

\vspace{4pt}
\begin{minipage}{0.95\textwidth}
\footnotesize
\textit{Note.} $B$ is measured in tokens. Candidates are the top 100 chunks;
whole chunks are added in rank order, a chunk that does not fit is skipped
and packing continues, and units already delivered are not charged again.
\emph{Graph expansion}: the top seeds retrieved by similarity are expanded
along a graph and neighbors are added with a decaying weight; the graph is
the positional adjacency of chunks for the baselines and the Mapper graph for
$M_1$, $M_2$, and $M_4$. A neighbor of a seed receives score $w^{h}s$, where $s$ is the similarity
of its seed, $w$ the expansion weight, and $h$ the hop; the rest of the
ranking continues by similarity. Expansion parameters (weight, hops, seeds)
were calibrated per method on the calibration half: Fixed~1 (0.98, 2, 5), Fixed~3 (0.98, 1, 5),
Semantic p50 (0.97, 2, 5), $M_1$ (0.90, 2, 2), $M_2$ (0.95, 1, 5), and
$M_4$ (0.95, 2, 10). \emph{Tokens to first hit}: median number of tokens
delivered before the first relevant unit appears. Between 95.0\% and 97.5\%
of queries obtain at least one hit within $k=100$ for every method.
\end{minipage}
\end{table}

\subsection{Boundary Quality}

Table~\ref{tab:boundaries} evaluates where each method places its cuts. On
the reference-free measures, $M_1$ and $M_2$ reach the highest boundary
contrast ($0.0789$), followed by the semantic baseline ($0.0688$) and $M_4$
($0.0175$), all above random cuts ($p<0.001$), while Fixed~3 is not
($0.0022$, $p=0.146$). The difference between Mapper and the semantic method
is descriptive, as no direct inferential comparison between them was made.
Internal coherence is likewise above random for $M_1$, $M_2$, and the
semantic baseline ($p=0.005$), but not for $M_4$ ($p=0.119$) or Fixed~3
($p=0.383$).

Against the reference boundaries (end of each gold answer) the picture
differs. Fixed~3 and the semantic baseline beat random cuts on both $P_k$ and
WindowDiff. $M_1$ and $M_2$ are only marginally better than random on $P_k$
($0.359$ against $0.363$, $p=0.003$) and worse than random on WindowDiff
($0.858$ against $0.836$, $p=1.000$), because they cut at 1{,}635 of the
1{,}732 possible positions while the reference has 657 boundaries. $M_4$ is
not better than random on either measure. Mapper cuts thus fall at points of
lower semantic similarity, but do not reproduce the answer boundaries of the
reference.

\begin{table}[htbp]
\centering
\footnotesize
\setlength{\tabcolsep}{4pt}
\caption{Boundary quality of each segmentation against random segmentations
with the same number of boundaries. For contrast and coherence, higher is
better; for $P_k$ and WindowDiff, lower is better.}
\label{tab:boundaries}
\begin{tabular}{l rr rr rrr rrr}
\toprule
 & \multicolumn{2}{c}{Contrast} & \multicolumn{2}{c}{Coherence}
 & \multicolumn{3}{c}{$P_k$} & \multicolumn{3}{c}{WindowDiff} \\
\cmidrule(lr){2-3}\cmidrule(lr){4-5}\cmidrule(lr){6-8}\cmidrule(lr){9-11}
Method & value & $p$ & value & $p$ & value & random & $p$ & value & random & $p$ \\
\midrule
Fixed 1 & -- & -- & -- & -- & 0.362 & 0.362 & 1.000 & 0.879 & 0.879 & 1.000 \\
Fixed 3 & 0.0022 & 0.146 & 0.949 & 0.383 & 0.446 & 0.484 & 0.003 & 0.527 & 0.596 & $<0.001$ \\
Semantic p50 & 0.0688 & $<0.001$ & 0.961 & 0.005 & 0.353 & 0.431 & $<0.001$ & 0.589 & 0.621 & 0.004 \\
$M_1$ & 0.0789 & $<0.001$ & 0.981 & 0.005 & 0.359 & 0.363 & 0.003 & 0.858 & 0.836 & 1.000 \\
$M_2$ & 0.0789 & $<0.001$ & 0.981 & 0.005 & 0.359 & 0.363 & 0.003 & 0.858 & 0.836 & 1.000 \\
$M_4$ & 0.0175 & $<0.001$ & 0.944 & 0.119 & 0.560 & 0.536 & 0.981 & 0.613 & 0.597 & 0.922 \\
\bottomrule
\end{tabular}

\vspace{4pt}
\begin{minipage}{0.95\textwidth}
\footnotesize
\textit{Note.} \emph{Contrast}: mean cosine similarity between adjacent units
($i$, $i{+}1$) inside the same chunk minus that between adjacent units
separated by a cut; the null places the same number of cuts at random.
\emph{Coherence}: mean cosine similarity of each unit to its chunk centroid,
over chunks of at least two units; the null draws contiguous blocks of the
same sizes. $P_k$ and WindowDiff are computed against the 657 reference
boundaries given by the end of each gold answer, with window $k=2$ units
(half the mean answer length). $p$-values are one-sided empirical $p$-values against random
segmentations, $p=(1+b)/(1+R)$, with $R=2{,}000$ random segmentations for
contrast, $P_k$, and WindowDiff and $R=200$ for coherence; the smallest attainable values are
therefore $0.0005$ and $0.005$. Fixed~1 places a boundary after every unit,
so its random counterpart is identical ($p=1$) and contrast and coherence
are undefined. The reported significance tests compare each segmentation strategy
against random segmentations; they do not establish statistical superiority of
Mapper over the semantic baseline.
\end{minipage}
\end{table}

\begin{figure}[htbp]
  \centering
  \includegraphics[width=\textwidth]{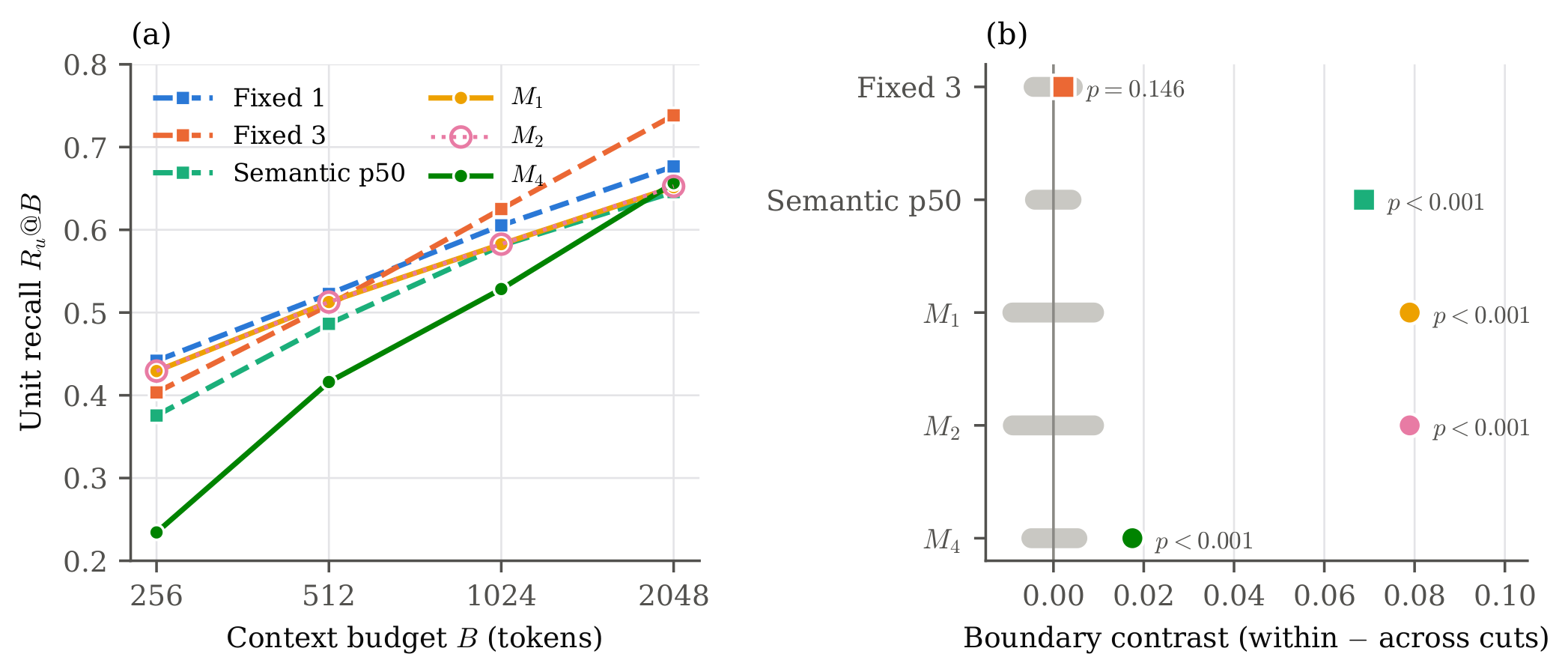}
  \caption{Evaluation on the 320 test queries. (a) Unit recall at equal
  token budget with similarity retrieval (Table~\ref{tab:retrieval-budget}); $M_2$ coincides with
  $M_1$ and is drawn hollow. (b) Boundary contrast of each method (marker)
  against the 95\% range of 2{,}000 random segmentations with the same
  number of cuts (gray band); $p$-values as in Table~\ref{tab:boundaries}.}
  \label{fig:evaluation}
\end{figure}

\section{Conclusions}
We evaluated a TDA/Mapper-based chunking method (\texttt{TopologicalSplitter}) for
RAG retrieval over a Spanish-language corpus of 1{,}733 sentences, comparing
it against fixed-size and semantic baselines on 320 test queries. All
methods were calibrated on a separate half of the queries. Three Mapper
strategies were assessed: $M_1$ (each node yields a chunk), $M_2$ (nodes are
merged when their Jaccard overlap is at least $\tau = 0.3$), and $M_4$ (nodes
are turned into contiguous, non-overlapping spans).

In retrieval, Mapper does not improve on the baselines. Under small token
budgets $M_1$ is close to the fixed one-sentence baseline ($R_u = 0.429$
against $0.442$ at 256 tokens, and $0.513$ against $0.522$ at 512 tokens),
which is consistent with its chunks being almost single sentences ($1.07$
units per chunk on average). At larger budgets the fixed three-sentence
baseline is best ($0.738$ at 2{,}048 tokens against $0.652$ for $M_1$).
$M_4$ performs worst under tight budgets ($0.234$ at 256 tokens), since its
larger chunks consume the budget quickly, and reaches the level of the other
Mapper strategies only at 2{,}048 tokens ($0.656$). Expanding retrieval along
the Mapper graph did not help, whereas expanding along the positional
adjacency of chunks improved the baselines (Fixed~1 rose from $0.442$ to
$0.559$ at 256 tokens). In this corpus, the Mapper graph adds no retrieval
signal beyond direct similarity of e5 embeddings.

The evidence on boundaries is mixed. Measured against random segmentations
with the same number of cuts, $M_1$ and $M_2$ registered a boundary contrast
of $0.0789$, compared with $0.0688$ for the semantic method, $0.0175$ for
$M_4$, and $0.0022$ for the fixed three-sentence baseline. $M_1$, $M_2$, $M_4$,
and the semantic method showed evidence of non-random boundaries
($p < 0.001$), whereas the fixed baseline did not ($p = 0.146$). The
difference between Mapper and the semantic method is descriptive, as no
direct inferential comparison between them was made. Against the reference
boundaries given by the end of each gold answer, however, Mapper did not
reproduce the document structure: $M_1$ and $M_2$ were only marginally better
than random on $P_k$ and worse on WindowDiff, and $M_4$ was not better than
random on either measure, while the fixed and semantic baselines were.

These findings suggest that Mapper places its cuts where adjacent sentences
are less similar, without showing a general advantage in retrieval or in
agreement with the reference segmentation. The results are conditional on
the corpus, the e5 embedding model, the parameter grids, and the queries used.

A further lesson concerns calibration. Mapper's parameters are not
transferable as fixed values: the clustering threshold of $0.3$ that was
reasonable in our preliminary setting disabled clustering altogether under
e5, whose inter-sentence distances concentrate between $0.16$ and $0.18$, and
within the same corpus the selected threshold differed by strategy
($\theta = 0.10$ for $M_1$ and $M_2$, $\theta = 0.18$ for $M_4$). Likewise,
a fixed Jaccard threshold for merging nodes in $M_2$ merged almost the whole
graph and had to be derived from the observed distribution. These parameters
therefore depend on the distance distribution induced by the embedding model
and on the segmentation unit, and are likely to depend on the type of
document as well.

\section{Remarks and Future Directions}\label{sec:future}

Several limitations should be noted. Due to time and computing constraints,
we were unable to exhaustively explore the full hyperparameter space, including the
e5 clustering threshold, the Mapper cover parameters, and the $M_3$ configuration.
In particular, while $M_1$ yielded competitive results, we were unable to
determine an optimal overlap threshold for $M_2$, so its boundary-contrast result
should be read with that caveat. A more systematic search over these
hyperparameters, especially the overlap in $M_2$, remains an open direction for
future work.

We expect that each corpus requires its own calibration; testing this across
document types with different structures (for example, legal texts, technical
manuals, or transcripts) remains an important direction for future work.

Although the $M_{3}$ integration pathway was not implemented in the current pipeline, a promising alternative for generating multi-node chunks lies in graph-based community detection. By applying the Louvain or Leiden algorithms~\cite{traag2019louvain} over the Mapper graph $G_{\mathrm{Mapper}}$, one can systematically identify tightly coupled regions of nodes and merge their underlying text segments into semantically coherent macro-chunks.

\begin{figure}[ht!]
    \centering
    \begin{subfigure}{0.3\linewidth}
        \centering
        \includegraphics[width=\linewidth]{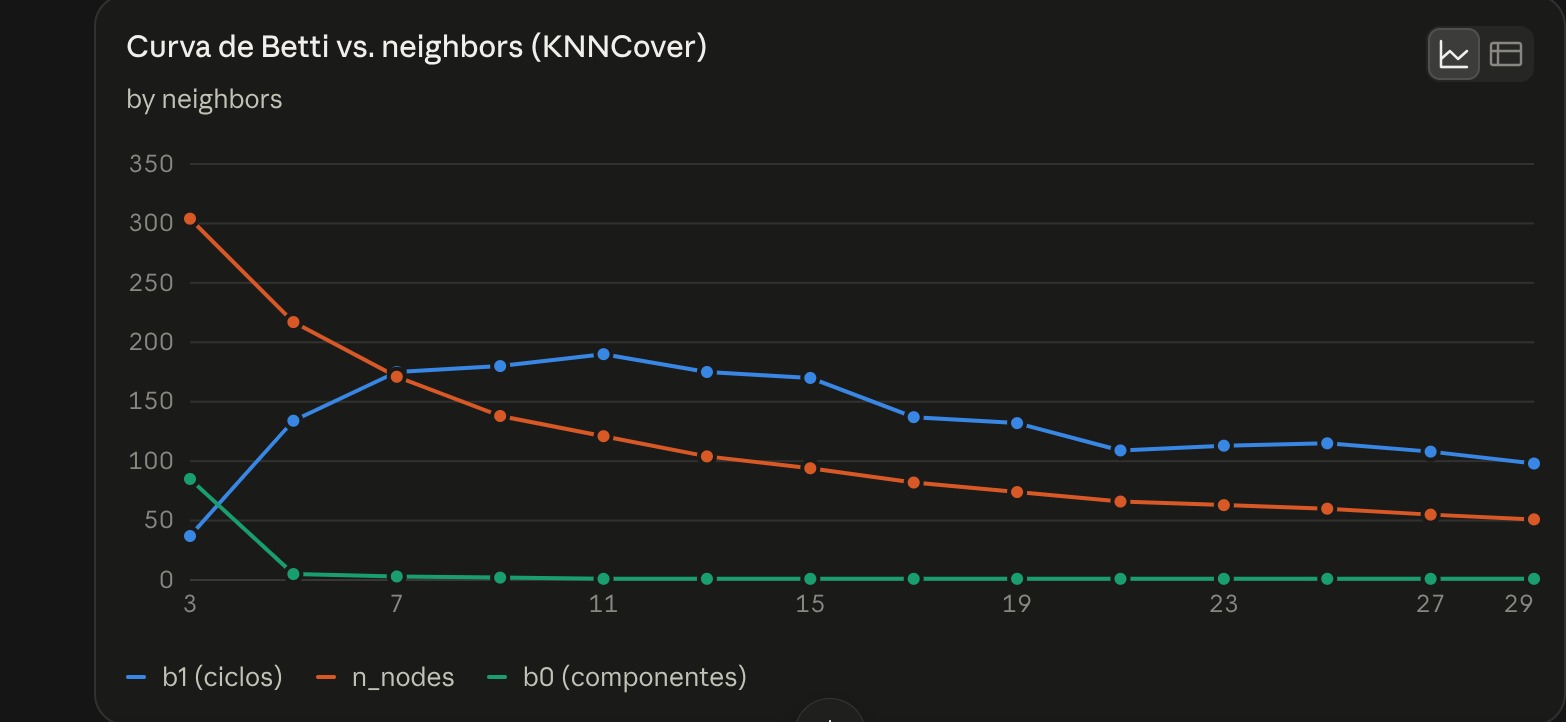}
        \caption{$k$NN}
        \label{fig:bett-knn}
    \end{subfigure}
    \hfill
    \begin{subfigure}{0.3\linewidth}
        \centering
        \includegraphics[width=\linewidth]{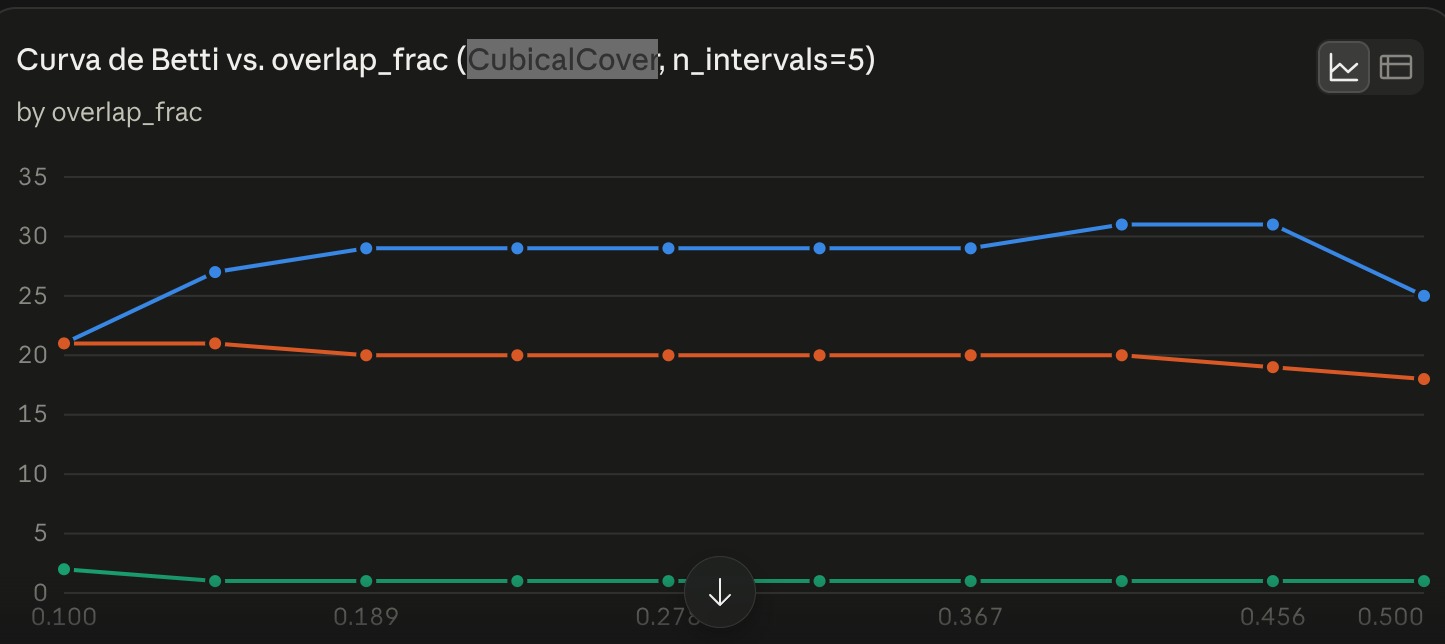}
        \caption{Overlap}
        \label{fig:bett-overlap}
    \end{subfigure}
    \hfill
    \begin{subfigure}{0.3\linewidth}
        \centering
        \includegraphics[width=\linewidth]{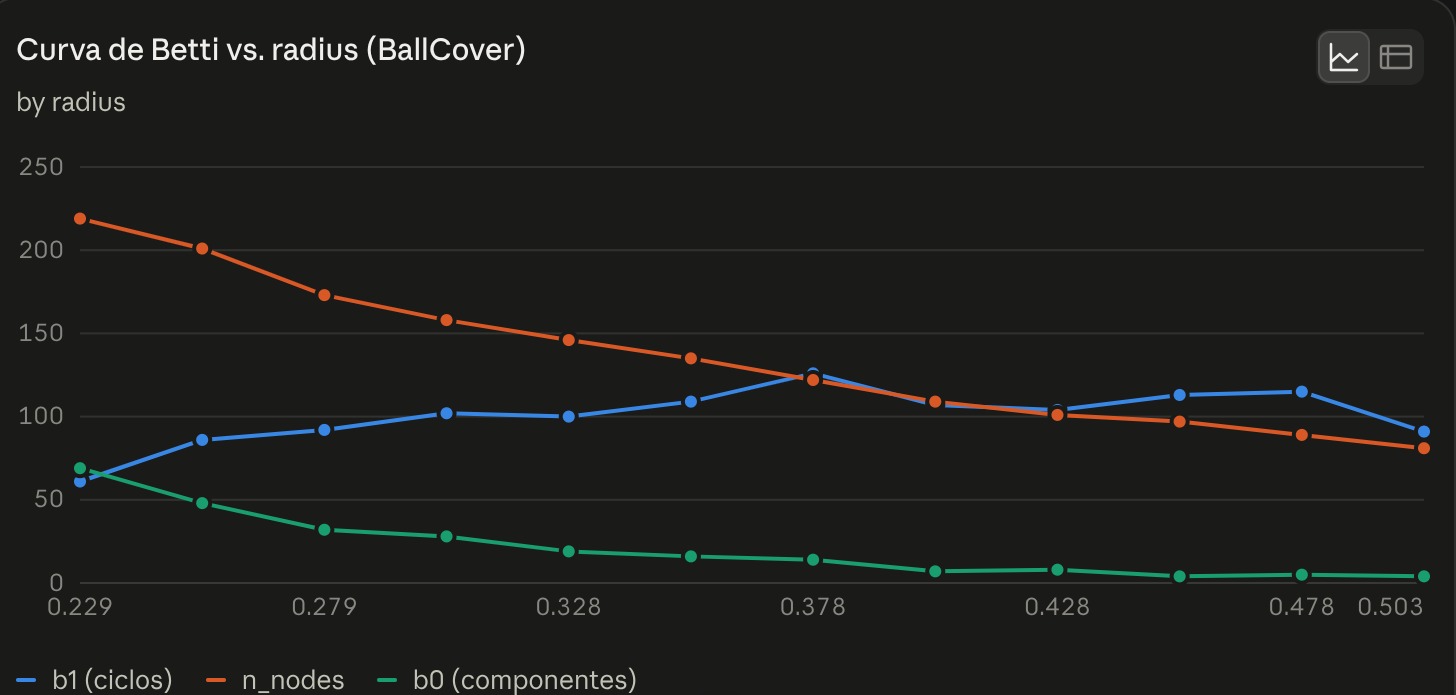}
        \caption{Radius}
        \label{fig:bett-radius}
    \end{subfigure}
    \caption{Explorations of Betti numbers and the Mapper algorithm.}
    \label{fig:betti-relations}
\end{figure}

Finally, our framework incorporates a diagnostic Python module leveraging the \texttt{NetworkX} library~\cite{networkx} to extract the \emph{connected components}\footnote{A \emph{connected component} of an undirected graph is a maximal subgraph in which there exists a path between any pair of vertices. In the context of topological data analysis, these correspond to the disjoint, path-connected subsets of the underlying space.} and compute the \emph{Betti numbers}\footnote{The $k$-th \emph{Betti number}, denoted $\beta_k$, is a fundamental topological invariant defined as the rank of the $k$-th homology group $H_k(X)$. For a graph $G = (V, E)$, only the first two Betti numbers are non-trivial: $\beta_0$ measures the number of path-connected components, while $\beta_1 = |E| - |V| + \beta_0$ quantifies the number of independent $1$-dimensional cycles.} of the Mapper graph $G_{\mathrm{Mapper}}$. As demonstrated in Figure~\ref{fig:betti-relations}, tracking the evolution of $\beta_0$ and $\beta_1$ across varying cover configurations illustrates how macroscopic topological features emerge and persist across different scales of resolution. This empirical observation motivates a compelling theoretical question for future research:

\begin{openp}\label{open:1}
    Can topological invariants like Betti numbers be utilized as an unsupervised objective function to automatically tune and select optimal Mapper hyperparameters for semantic text segmentation?
\end{openp}

\subsection*{Statement on AI Use}
We used a mix of large-language models for some light proofreading, grammatical help, and assistance making some of the diagrams. We did not use any AI for exploration, brainstorming, computation, mathematical reasoning, proving, or in any other capacity than those mentioned.

\subsection*{Code and Data Availability}
The Spanish-language dataset description, preprocessing scripts, Mapper
chunking implementation (\texttt{TopologicalSplitter}), and evaluation
notebooks used to reproduce all tables and figures are available at
\url{https://github.com/yilber-diaz9/TDA_RAG}.

\bibliographystyle{ieeetr}
\bibliography{bio}

\end{document}